\documentclass[a4paper,11pt]{article}

\pdfoutput=1

\usepackage{jheppub}
\usepackage{amsfonts}
\usepackage{float}
\usepackage{hyperref}
\usepackage[dvipsnames]{xcolor}
\usepackage{caption}
\usepackage{subcaption}

\usepackage{soul}
\usepackage{amsmath,amssymb,bm}
\usepackage{graphicx,booktabs,enumitem,color}
\providecommand{\acknowledgments}{\section*{Acknowledgments}}

\newcommand{\Up}{\Upsilon}
\newcommand{\Ocal}{\mathcal{O}}
\newcommand{\Acal}{\mathcal{A}}
\newcommand{\Mp}{M_{\rm Pl}}
\newcommand{\dmu}{\Delta\mu}
\newcommand{\Rcal}{\mathcal{R}}

\setcitestyle{square, numbers, comma, sort&compress}

\title{\boldmath Holographic warm inflation: an explicit model and its confrontation with the CMB}

\author{Rudnei O. Ramos}
\affiliation{Departamento de F\'{\i}sica Te\'orica,
  Universidade do Estado do Rio de Janeiro,
  20550-013 Rio de Janeiro, RJ, Brazil}
\emailAdd{rudnei@uerj.br}

\abstract{
Warm inflation requires a sustained transfer of energy from the inflaton to a thermal bath without spoiling the flatness
of the inflaton potential, a requirement that has made explicit microscopic realizations difficult. Sundrum and Xu have
recently proposed that the bath can be a strongly coupled conformal field theory with a five-dimensional gravity dual, to
which the inflaton couples derivatively, through a chemical potential for a global charge. We construct an explicit
realization of this idea and study its background and perturbation dynamics. The holographic sector is fixed by a
consistent truncation of type IIB supergravity, in which the bath is the charged black brane of minimal gauged
supergravity and the charge is an $R$-symmetry; four-dimensional gravity is induced as in the Randall--Sundrum II
setup, and the inflaton is an $R$-axion with a Kaloper--Sorbo monodromy potential. We compute holographically the
finite-frequency response of the bath, which controls the friction, the noise and the kinetic term of the inflaton. The resulting
dissipation coefficient is very simple: it is proportional to the inflaton velocity and independent 
of the temperature. We derive the closed four-dimensional equations for
the inflaton, the bath energy density and its charge, together with their linear perturbations. 
A numerical study of the background and perturbation dynamics allows us to determine a
band of viable parameters in the strong dissipative regime of warm inflation, with sub-Planckian field excursions and
whose predictions for the scalar spectral index and the
tensor-to-scalar ratio agree with the Planck, ACT and SPT data.
}

\begin{document}
\maketitle

\section{Introduction}\label{sec:intro}

The inflationary paradigm is usually realized in its cold form, cold inflation (CI): during inflation the inflaton is decoupled from other
fields, the universe is in a vacuum state, the primordial perturbations originate from quantum fluctuations of the
inflaton, and a separate reheating phase converts the inflaton energy into radiation afterwards. In warm inflation (WI)
\cite{Berera:1995ie,Berera:1995wh} the inflaton is instead coupled to other degrees of freedom strongly enough to
transfer energy to them continuously during inflation, so that a thermal bath with temperature $T>H$, where $H$ is the Hubble
parameter, is maintained while the inflaton field $\phi$ slowly rolls (see refs.~\cite{Berera:2008ar,Kamali:2023lzq,Berera:2023liv} for reviews). 
The energy transfer is
described by a dissipation coefficient $\Up$, which adds a friction term $\Up\dot\phi$ to the inflaton equation of motion 
and a source term to the radiation energy density, and its size relative to the expansion rate is measured by the
dissipation ratio $Q\equiv\Up/3H$, with $Q\ll1$ and $Q\gg1$ the weak and strong dissipative regimes.
Since the bath is present from the start, no separate reheating phase is needed in principle, and
the primordial curvature perturbation is seeded by classical thermal and dissipative fluctuations of the bath rather than by
quantum vacuum fluctuations. These features have well-known consequences: the additional friction allows for slow roll on
steeper potentials and with smaller field excursions, which has made WI attractive in connection with the swampland
conjectures \cite{Motaharfar:2018zyb,Das:2018rpg} and has motivated its realization in string-theory constructions,
such as fibre inflation in type IIB flux compactifications \cite{Chakraborty:2025yms}, axion--dilaton models
inspired by the heterotic string \cite{Berera:2025jbj} and brane inflation in warped throats \cite{Chakraborty:2026eep};
the tensor-to-scalar ratio is generically suppressed, and the
predictions for the scalar spectral index and non-Gaussianity differ from those of the corresponding
cold models~\cite{Bastero-Gil:2014raa,Mirbabayi:2022cbt}.

Building explicit microscopic models of WI has, however, proved difficult. An inflaton coupled directly to light fields
gives them masses that vary with the inflaton field, and the thermal corrections induced by the bath tend to spoil the
flatness of the potential. Early quantum field theory analyses showed that sustained dissipation is hard to obtain with
couplings small enough to keep these corrections under control \cite{Berera:1998gx,Yokoyama:1998ju}.
Since then, many proposals have been suggested in the literature that would be able to support
WI~\cite{Berera:1998px,Bastero-Gil:2010dgy,Bastero-Gil:2012akf,Bastero-Gil:2016qru,Berghaus:2019whh,Laine:2021ego,Broadberry:2025ggb,Berghaus:2025dqi,ORamos:2025uqs}.
Some of these constructions have, in turn, faced constraints from the thermodynamics of the bath and
from the consistency of the effective description at the required couplings and temperatures
\cite{Bastero-Gil:2026ypn,Ghoshal:2026qio,Ghoshal:2026vtp,Mojahed:2026brt,Mukaida:2026dxt}. On the perturbation side, a temperature-dependent
dissipation coefficient couples the bath fluctuations back to the inflaton and leads to a growing mode in the scalar
spectrum \cite{Graham:2009bf,Bastero-Gil:2014jsa}, which strongly constrains the strong dissipative regime and must be
computed numerically for each model~\cite{Rodrigues:2025neh}.

A common thread in all the difficulties in constructing a consistent microscopic realization of WI
is that a weakly coupled bath must be kept in equilibrium by interactions that
are fast compared with the expansion rate, while the coupling to the inflaton must be large enough to produce dissipation
but small enough not to destabilize the potential. Sundrum and Xu (SX below) have recently proposed a different
route~\cite{Sundrum:2026jsb}. The bath is a strongly coupled conformal field theory (CFT) with a large number of colours $N_c$ and a five-dimensional
gravity dual~\cite{Maldacena:1997re,Gubser:1998bc,Witten:1998qj}, in which thermal equilibrium is automatic and is
described by a black brane horizon. The inflaton couples to the CFT only through its derivative, as a chemical potential
$\mu_0=\dot\phi/F$ for a global $U(1)$ charge, where $F$ is the energy scale of the coupling, and a soft explicit breaking of that symmetry by a charged operator converts
the injected chemical potential into a charge-violation rate, i.e.\ into friction. Since the inflaton enters only through
derivative couplings, $\partial_\mu\phi$, its potential receives no thermal corrections. SX construct the dual geometry of
a slowly rolling de~Sitter background with a steady thermal bath, identify a regular quantum state that generalizes the
Bunch--Davies vacuum, and compute the background friction in the exactly scale-invariant limit. They leave for future
work the choice of a specific CFT, of an inflaton potential, the time-dependent background evolution and the primordial
spectrum.

In this paper we construct an explicit realization of the SX proposal and study both its background and perturbation
dynamics\footnote{The holographic WI
construction of SX should not be confused with other WI studies called ``holographic'' in the literature, which rely on
holographic dark energy or holographic cosmology,
e.g.~\cite{Mohammadi:2021gvf,Ghosh:2024jvs,Bouabdallaoui:2022wyp}.}. 
Our aim is a model in which the microscopic input is fixed as far as possible, so that its predictions can be
confronted with the cosmic microwave background (CMB) data. To this end, we proceed here by taking the following steps:
\begin{itemize}[leftmargin=*]
 \item We fix the holographic sector by a known string embedding: the consistent truncation of type IIB supergravity of
       Gubser, Herzog, Pufu and Tesileanu (GHPT) \cite{Gubser:2009qm}, in which the SX bath is exactly the charged black
       brane of minimal gauged supergravity. This fixes the dimension of the charged operator $\Ocal$, $\Delta_\Ocal=3$, and the
       ratio between the total and the charged degrees of freedom of the CFT, $r_J=\sqrt6$; the global charge is an $R$-symmetry. We take four-dimensional gravity to be induced as
       in the Randall--Sundrum II (RS2) setup \cite{Randall:1999vf,Gubser:1999vj}, which fixes $N_c$ in terms of the
       coupling scale.
 \item The inflaton is the $R$-axion, the phase of the soft symmetry-breaking parameter, with a Kaloper--Sorbo monodromy
       potential \cite{Kaloper:2008fb,Kaloper:2011jz}.
 \item We compute holographically the finite-frequency response of the bath to the rolling inflaton. In the steady state the
       charged operator is driven at a frequency much larger than the temperature, where the bath responds as the vacuum of the
       CFT. As a result, the dissipation coefficient is, to good accuracy, proportional to the inflaton velocity and independent
       of the temperature and of the charge of the bath. The same response gives the noise and a correction to the kinetic
       term of the inflaton.
 \item We derive closed four-dimensional equations for the inflaton, the bath energy density and the bath charge, valid
       along the whole inflationary trajectory, together with their linear perturbations and the stochastic noise.
 \item We solve them with a new numerical code, built along the lines of WI2easy~\cite{Rodrigues:2025neh} and
       validated against it in the limit common to both, and we
       impose every consistency condition of the construction from the horizon crossing of the CMB scales to the end of
       inflation. We then compare the results with the CMB data from Planck~\cite{Planck:2018jri},
       ACT DR6~\cite{AtacamaCosmologyTelescope:2025blo,AtacamaCosmologyTelescope:2025nti}, SPT-3G~\cite{SPT-3G:2025bzu}
       and BICEP/Keck~\cite{BICEP:2021xfz}.
\end{itemize}
We find that the model is viable in a broad range of the dissipation ratio, from $Q_*\simeq18$ to several hundreds,
with $T_*/H_*\simeq2$, where a star denotes the value at the horizon crossing of the pivot scale of the CMB, $0.05\,{\rm Mpc}^{-1}$. The field excursion is sub-Planckian for $Q_*\gtrsim140$. The growing mode of standard WI is absent, and the noise is dissipative shot noise with an effective
temperature well above the bath temperature $T$. For a quadratic potential the scalar spectral index lies inside the Planck range.

The remainder of this paper is organized as follows. In section~\ref{sec:SX}, we review the SX construction and discuss why the bath is in
thermal equilibrium. In section~\ref{sec:model}, we present the explicit model, its dissipation coefficient and the background
equations, summarize the perturbation equations and list the consistency conditions. Section~\ref{sec:results}
contains the numerical results: the background dynamics for representative values of $Q_*$, the viable region of
parameter space and the comparison with observations; it closes with the requirements for the post-inflationary
evolution and the issues left for further study. In section~\ref{sec:conclusions}, we give our conclusions. The holographic computation, the
perturbation equations and the numerical implementation are described in appendices~\ref{app:holo},
\ref{app:pert} and \ref{app:numerics}. In this work, we use natural units, $\hbar=c=k_{\rm B}=1$, the metric signature $(-,+,+,+)$ and the reduced Planck mass
$\Mp=2.435\times10^{18}$\,GeV, and set $\Mp=1$ where convenient.

\section{The Sundrum--Xu construction}\label{sec:SX}

Let us start by briefly reviewing the SX construction.

\subsection{Five-dimensional setup}

The five-dimensional theory of SX is Einstein--Maxwell gravity with a negative cosmological constant, a $U(1)$ gauge
field $A_M$, with $M$ the five-dimensional index, and a charged bulk scalar (Higgs) $\Phi$, whose charge is the gauge coupling $g_5$, on a Randall--Sundrum II background cut off by
an ultraviolet (UV) brane. In the conformal radial coordinate $z$ of the anti-de Sitter (AdS) space, the UV brane sits at
$z_{\rm uv}\simeq1/k$, where $k=1/L$ is the AdS curvature scale and $L$ the AdS radius. The UV brane carries
four-dimensional gravity and the inflaton. The data of the dual CFT enter through \cite{Sundrum:2026jsb}
\begin{equation}
 \kappa_5k^3=\Big(\frac{2\pi}{N_c}\Big)^2,\qquad g_5^2k=r_J^2\Big(\frac{2\pi}{N_c}\Big)^2,
 \label{eq:dict}
\end{equation}
where $\kappa_5=8\pi G_5$, with $G_5$ the five-dimensional Newton constant, $N_c$ counts the effective number of colours
and $r_J$ is the ratio between the total number of degrees of freedom of the CFT and its charged content. The boundary
conditions on the UV brane,
\begin{equation}
 \Phi(z_{\rm uv})=k^{\Delta_\Ocal-5/2}S_\Ocal,\qquad g_5A_\mu(z_{\rm uv})=\frac{\partial_\mu\phi}{F},
 \label{eq:bcUV}
\end{equation}
correspond to the deformation of the CFT,
\begin{equation}
 \delta\mathcal L=\frac1F\,\partial_\mu\phi\,J^\mu+S_\Ocal\,\Ocal+S_\Ocal^*\,\Ocal^\dagger,
 \label{eq:deltaL}
\end{equation}
where $J^\mu$ is the conserved current dual to $A_M$, $\Ocal$ is a charged primary operator of dimension $\Delta_\Ocal$
dual to $\Phi$, $S_\Ocal$ is its source, of mass dimension $4-\Delta_\Ocal$, and $F$ is the scale of the derivative
coupling. The first term in eq.~\eqref{eq:deltaL} acts as a chemical potential $\mu_0=\dot\phi/F$ injected into the
CFT. The source $S_\Ocal$ breaks the $U(1)$ explicitly and allows the injected charge to be converted into energy of the
bath. The non-renormalizable coupling $\partial_\mu\phi J^\mu/F$ requires the CFT to be cut off at $k\lesssim F$.

\subsection{The steady state}

During slow roll the bath is described by a black brane with temperature $T=\kappa_h/(2\pi)$, where $\kappa_h$ is the
surface gravity of its horizon, and charge parameter $0\le q<1$, where $q=1$ is extremality, in a de~Sitter background
with expansion rate $H$. Regularity at the future horizon fixes the near-horizon geometry, and the dimensionless ratio
\begin{equation}
 \alpha\equiv\frac{H}{\kappa_h}=\frac{H}{2\pi T}
 \label{eq:alpha}
\end{equation}
controls the corrections to the static black brane: for $\alpha\ll1$ the solution is the Reissner--Nordstr\"om--AdS
(RN-AdS) charged black brane \cite{Chamblin:1999tk} plus $O(\alpha)$ corrections, and the horizon value $\Phi_h$ of the
Higgs obeys $M_h^2/k^2=36\,\alpha\,q^2+O(\alpha^2)$, where $M_h^2\equiv2g_5^2\Phi_h^2$ is the squared mass that the Higgs gives to the
gauge field at the horizon \cite{Sundrum:2026jsb}. The bath
energy density $\rho_r$, pressure $p_r$ and charge density $n$ are those of the RN-AdS brane,
\begin{equation}
 \rho_r=3p_r=\frac{3}{32}\Big(\frac{N_c}{2\pi}\Big)^2\frac{1+2q^2}{(1-q^2)^4}\kappa_h^4,\qquad
 n=\frac{\sqrt3}{4r_J}\Big(\frac{N_c}{2\pi}\Big)^2\frac{q}{(1-q^2)^3}\kappa_h^3,\label{eq:rhon}
\end{equation}
and at leading order in $\alpha$ the background friction $\gamma_b$, defined by the (slow-roll) inflaton equation
$3H\dot\phi+V'=-\gamma_b\dot\phi$, where $V(\phi)$ is the inflaton potential and $V'=dV/d\phi$, is
\begin{equation}
 \gamma_b=\frac{9\Sigma H}{2(1-q^2)^3}\Big(\frac{q\kappa_hN_c}{2\pi r_JF}\Big)^2,\qquad\Sigma\equiv\frac{1-q^2}{1+2q^2}.
 \label{eq:gammab}
\end{equation}
The steady state is maintained by the balance of energy and charge production against dilution,
\begin{equation}
 4H\rho_r=\gamma_b\dot\phi^2,\qquad 3Hn=\gamma_bF\dot\phi.\label{eq:balance}
\end{equation}
Equation~\eqref{eq:gammab} makes explicit an important feature of the construction: strong friction, $\gamma_b\gg H$, at
temperatures below the cutoff, $T<F$, requires $N_c\gg1$, and slow roll requires $F\ll\Mp$ \cite{Sundrum:2026jsb}. The
factor $\Sigma\le1$ accounts for the screening of the drive by the charge accumulated in the bath; we derive it, and
show that $\gamma_b$ is the steady-state value of the dissipation coefficient of the model, in section~\ref{sec:bath}.

\subsection{Thermal equilibrium of the bath}\label{sec:thermal}

WI assumes that the radiation produced by the inflaton is in, or close to, thermal equilibrium. In weakly
coupled models this has to be checked case by case, by comparing the relevant interaction rates with $H$. In the
holographic construction the situation is different, and it is worth stating why the bath can be treated as a thermal
fluid and where the approximation could fail. Each requirement found here becomes a quantitative condition in
section~\ref{sec:conditions}, where all the consistency conditions of the construction are collected.
\begin{enumerate}[label=(\roman*),leftmargin=*]
 \item \emph{The state.} The bulk solution has a regular future horizon whose surface gravity fixes $T=\kappa_h/2\pi$.
       SX show that there is a natural regular state, the analogue of the Bunch--Davies vacuum, whose late-time
       correlators are insensitive to the null singularity of the geometry in the infinite past
       \cite{Sundrum:2026jsb}. At leading order in $\alpha$ the CFT correlators in this state are those of the thermal
       (Kubo--Martin--Schwinger) state of the RN-AdS brane, with temperature $T$ and chemical potential $\mu$, the one conjugate to the charge density $n$.
 \item \emph{Relaxation.} In a strongly coupled large-$N_c$ plasma, perturbations of the equilibrium state decay as
       $e^{-\gamma_nt}$, where $\omega_n=\Omega_n-i\gamma_n$ are the quasinormal modes (QNMs) of the black brane, i.e.\
       the poles of the retarded correlators in the complex frequency plane~\cite{Kovtun:2005ev,Berti:2009kk}. Their
       decay rates are of order $T$ and independent of $N_c$ at leading order. We denote by $\gamma_{\rm QNM}$ the
       smallest decay rate in the channel of the charged operator $\Ocal$ at zero momentum: it sets the relaxation time
       $1/\gamma_{\rm QNM}$ of the operator that produces the dissipation and, as we shall see, the correlation time of
       its noise. For the model of section~\ref{sec:model}, $\gamma_{\rm QNM}\simeq5.5\,T$ at $q=0$, and it decreases as
       $q$ grows (appendix~\ref{app:holo}). Far-from-equilibrium initial states also
       thermalize on a time scale of order $1/T$, through horizon formation in the dual geometry
       \cite{Chesler:2008hg,Balasubramanian:2010ce}. Unlike in weakly coupled WI, no small coupling suppresses these
       rates, and the condition for local equilibrium is simply $H\ll\gamma_{\rm QNM}$, i.e.\ $T/H$ above a number of
       order one.
 \item \emph{Departure from equilibrium due to the drive.} The inflaton continuously injects energy into the bath, at
       the rate $\gamma_b\dot\phi^2=4H\rho_r$ per unit volume in the steady state, eq.~\eqref{eq:balance}. During one
       relaxation time it injects $4H\rho_r/\gamma_{\rm QNM}$, i.e.\ a fraction
       \begin{equation}
        \varepsilon_{\rm ne}\equiv\frac{4H}{\gamma_{\rm QNM}}=\frac{8\pi}{\gamma_{\rm QNM}/T}\,\alpha
        \simeq(4.5\text{--}5.5)\,\alpha\qquad(q\le0.1)
        \label{eq:epsne}
       \end{equation}
       of the bath energy density, which is an estimate of the energy that has not yet relaxed to the local equilibrium
       state. It is of first order in $\alpha=H/2\pi T$, as are the corrections to the SX solution, which is the bulk
       dual of the driven state itself, so the departure from equilibrium is controlled by the same expansion parameter
       as the rest of the construction. The numerical coefficient is, however, large: in the viable region found in
       section~\ref{sec:scan}, $\varepsilon_{\rm ne}\simeq0.32$--0.40 at the horizon crossing of the pivot scale and
       0.02--0.05 at the end of inflation, as $T/H$ grows. Equation~\eqref{eq:epsne} is an order-of-magnitude estimate,
       not the size of the $O(\alpha)$ corrections to the quantities that enter the dynamics, which requires the
       $O(\alpha)$ bulk solution; we return to this point in section~\ref{sec:after}. The background must also
       change slowly on the relaxation time.
 \item \emph{Charge.} The bath charge is not in equilibrium with the source: it is produced at the rate set by the
       drive and relaxes on the Hubble time, through dilution and charge violation (section~\ref{sec:bath}), so the
       charge density is a slow variable with its own equation of motion. The bath is in equilibrium at the
       instantaneous values of $(T,\mu)$, while the operator $\Ocal$ is driven at the detuning $\dmu=\mu_0-\mu$. This
       non-equilibrium steady state is what produces friction, and its noise is not thermal at temperature $T$
       (section~\ref{sec:upsilon}).
 \item \emph{Back-reaction of the deformation.} The source is treated to leading order. The horizon value of the Higgs
       must therefore be small, $M_h^2/k^2=36\alpha q^2\ll1$, and the bath must stay away from the instability of the
       charged brane towards a hairy (superconducting) phase (section~\ref{sec:topdown}), near which the linear
       response to $S_\Ocal$ diverges.
\end{enumerate}
In short, the bath is thermal because it is strongly coupled; the conditions for this to hold are relaxation faster than
the expansion and a weak drive, both controlled by $H/T$.

\section{An explicit model}\label{sec:model}

We now propose an explicit model realization for the SX construction.

\subsection{The holographic sector}\label{sec:topdown}

SX treat $\Delta_\Ocal$ and $r_J$ as free parameters. Since the spectral function of $\Ocal$ controls the whole
dynamics, we fix them by a string embedding instead. GHPT~\cite{Gubser:2009qm} constructed a consistent truncation of type
IIB supergravity on any five-dimensional Sasaki--Einstein space, containing the metric, a $U(1)$ gauge field $A_\mu$ and
one complex scalar $\Psi=\eta\,e^{i\theta}$, with action given by
\begin{align}
 S&=\frac{1}{2\kappa_5}\int d^5x\sqrt{-g}\,\Big[R-\frac{L^2}{3}F_{\mu\nu}F^{\mu\nu}
   +\Big(\frac{2L}{3}\Big)^3\frac14\,\epsilon^{\lambda\mu\nu\sigma\rho}F_{\lambda\mu}F_{\nu\sigma}A_\rho\nonumber\\
 &\qquad-\frac12(\partial_\mu\eta)^2-\frac12\sinh^2\eta\,(\partial_\mu\theta-2A_\mu)^2
   +\frac{3}{L^2}\cosh^2\frac\eta2\,(5-\cosh\eta)\Big],\label{eq:ghpt}
\end{align}
where, in this subsection only, Greek indices run over the five bulk coordinates, $R$ is the Ricci scalar,
$F_{\mu\nu}=\partial_\mu A_\nu-\partial_\nu A_\mu$, $\epsilon^{\lambda\mu\nu\sigma\rho}$ is the Levi-Civita tensor, $L$
is the AdS radius and $2\kappa_5=16\pi G_5$. The scalar has a mass $m_\Psi$ given by $m_\Psi^2L^2=-3$ and is dual to the chiral primary of $R$-charge 2
and dimension $\Delta_\Ocal=3$, the lowest component of the $F$-term,
\begin{equation}
 \Ocal=W(Z_a)+\frac{1}{32\pi i}\sum_j\tau_j\,{\rm tr}\,\lambda_j^2,\label{eq:Ochiral}
\end{equation}
with $W$ the superpotential of the chiral fields $Z_a$, $\lambda_j$ the gauginos and $\tau_j$ the complexified gauge
couplings \cite{Gubser:2009qm}. At $\eta=0$ the truncation is minimal gauged supergravity, whose charged black brane is
precisely the RN-AdS brane of SX. Writing the action~\eqref{eq:ghpt} in the SX normalization, with canonical gauge field
$A_c=\sqrt{2/3}\,(L/\sqrt{\kappa_5})A$ and canonical Higgs $\Phi=\Psi/(2\sqrt{\kappa_5})$, one finds
$g_5=\sqrt6\,\sqrt{\kappa_5}/L$, and with $k=1/L$ and eq.~\eqref{eq:dict},
\begin{equation}
 \Delta_\Ocal=3,\qquad r_J^2=\frac{g_5^2}{\kappa_5k^2}=6.\label{eq:rJ}
\end{equation}
We have checked that the charge parameter $Q_{\rm GHPT}$ and chemical potential $\mu_{\rm GHPT}$ of the GHPT black brane,
mapped as $Q_{\rm GHPT}^2=2q^2$ and $\mu=2\mu_{\rm GHPT}$ (the chemical potential felt by an operator of charge 2),
reproduce the SX chemical potential and energy density exactly, with extremality at $q=1$. The source $S_\Ocal$ of the
chiral primary~\eqref{eq:Ochiral} is a soft deformation that breaks supersymmetry and the $R$-symmetry, of mass dimension
$4-\Delta_\Ocal=1$, and the $U(1)$ is the $R$-symmetry of the $\mathcal N=1$ description. The Chern--Simons term in
eq.~\eqref{eq:ghpt} vanishes on the homogeneous electric background and does not enter the scalar perturbations at linear
order.

GHPT also found that the charged brane develops scalar hair below the temperature $T_c\simeq0.0607\,\mu_{\rm GHPT}$
\cite{Gubser:2009qm}, a string realization of the holographic superconductor
instability~\cite{Gubser:2008px,Hartnoll:2008vx,Hartnoll:2008kx}. In SX variables the onset is at the charge parameter $q_c=0.818$. Near the
onset the linear response to $S_\Ocal$ diverges, and the bath must stay away from it.

For four-dimensional gravity we take the original RS2 setup \cite{Randall:1999vf} in its holographic
reading~\cite{Gubser:1999vj,Arkani-Hamed:2000ijo}, with no brane-localized Einstein--Hilbert term, for which the four-dimensional
Newton constant is $G_4=2G_5/L$ \cite{Gubser:1999vj}. With eq.~\eqref{eq:dict} this gives
\begin{equation}
 \Mp^2=\frac{1}{2\kappa_5k}\qquad\Rightarrow\qquad N_c=2\sqrt2\,\pi\,\frac{\Mp}{k}\simeq8.89\,\frac{\Mp}{k},
 \label{eq:RS2}
\end{equation}
which removes $N_c$ as a free parameter and makes $1/N_c^2$ and bulk curvature corrections negligible for $k\ll\Mp$. The
RS2 geometry is the simplest model of a warped throat; warm brane inflation in the warped throats of type IIB flux
compactifications has recently been studied in ref.~\cite{Chakraborty:2026eep}. Finally, we take the single-scale choice
$k=F$: the UV brane, where the inflaton lives, sets both the coupling and the cutoff of the CFT. This choice is made for definiteness and it satisfies the
bound $k\lesssim F$ of SX; other values are discussed in section~\ref{sec:scan}. The free parameters are
then the coupling scale $F$, the soft scale $|S_\Ocal|$, conveniently traded for
\begin{equation}
 \lambda\equiv\frac{|S_\Ocal|^2}{F^3},
 \label{eq:lambda}
\end{equation}
which has mass dimension $-1$ and is quoted below in units of $\Mp^{-1}$, and the inflaton potential. The dimensionless combination
$\lambda F=|S_\Ocal|^2/F^2$ will also be useful. We assume that the brane carries no other operators, besides the canonical kinetic term and the potential of the
inflaton.

\subsection{The inflaton: an \texorpdfstring{$R$}{R}-axion with a monodromy potential}\label{sec:inflaton}

In eq.~\eqref{eq:deltaL} the inflaton enters only through $\partial_\mu\phi$, so the bath sees only the injected chemical
potential $\mu_0=\dot\phi/F$, which is constant in slow roll. This is what makes a steady state possible, and it also
means that the bath free energy does not depend on $\phi$, so that the potential receives no thermal corrections. A
scalar coupled as $\zeta\phi\,\Ocal'$ to a neutral operator $\Ocal'$ of dimension $\Delta'$, with coupling constant $\zeta$, would instead drift the source and receive a thermal potential
$\propto(\zeta\phi)^2T^{2\Delta'-4}$. A scalar with only derivative couplings is a (pseudo-) Goldstone boson. Indeed, a bulk
gauge transformation with parameter $\phi/(g_5F)$ removes the boundary value of $A_\mu$ in eq.~\eqref{eq:bcUV} and moves
the inflaton into the phase of the source, $S_\Ocal\to S_\Ocal\,e^{-i\phi/F}$. The transformation $\Ocal\to e^{i\beta}\Ocal$,
$\phi\to\phi+\beta F$, with constant $\beta$, is therefore a symmetry of everything but the inflaton potential, and $\phi$ is a compact field of
period $2\pi F$: in the top-down embedding it is the phase of the complex soft parameter, an $R$-axion, and
$\mu_0=\dot\phi/F$ is its rotation rate. Axion directions are also the ones favoured for WI in string-inspired
multi-field models~\cite{Berera:2025jbj}. Whatever generates $V(\phi)$ must not couple to the CFT, otherwise a
temperature-dependent periodic potential would be induced.

A periodic potential, as in natural inflation~\cite{Freese:1990rb}, is not a suitable choice here. In the steady state
the injected chemical potential is much larger than the temperature, $\mu_0\ge17.4\,T$, eq.~\eqref{eq:fast} below. With $N$ the number of e-folds,
$dN=H\,dt$, the inflaton therefore moves by $d\phi/dN=\dot\phi/H=F\mu_0/H\ge17.4\,F\,T/H$ per e-fold, and during the
last 60 e-folds it winds $N_w$ times around the $U(1)$ circle of period $2\pi F$, where
\begin{equation}
 N_w=\frac{1}{2\pi F}\int d\phi=\frac1{2\pi}\int dN\,\frac{\mu_0}{H}\ge\frac{60\times17.4}{2\pi}\,\Big\langle\frac TH\Big\rangle
 \simeq170\,\Big\langle\frac TH\Big\rangle,
 \label{eq:winding}
\end{equation}
and where $\langle T/H\rangle$ is the average over those e-folds. A periodic potential $V\propto1-\cos(\phi/f)$, with decay constant $f$, must
change slowly over the field range $2\pi N_wF$ implied by eq.~\eqref{eq:winding}. This gives $f\gtrsim2N_wF$, i.e.\ a decay constant hundreds of times
larger than $F$, with no relation to the CFT. A monodromy potential needs no such hierarchy, since the shift symmetry is
broken by a non-periodic potential and the field can traverse many periods of the underlying axion
\cite{Silverstein:2008sg,McAllister:2008hb,Kaloper:2008fb}. We take the Kaloper--Sorbo mechanism
\cite{Kaloper:2008fb,Kaloper:2011jz}, in which the axion acquires its mass from a coupling to the field strength
$G_{\mu\nu\rho\sigma}=4\,\partial_{[\mu}C_{\nu\rho\sigma]}$ of a three-form gauge field $C_{\nu\rho\sigma}$,
\begin{equation}
 \mathcal L\supset-\frac1{48}G_{\mu\nu\rho\sigma}G^{\mu\nu\rho\sigma}+\frac{m}{24}\,\phi\,
 \epsilon^{\mu\nu\rho\sigma}G_{\mu\nu\rho\sigma},
 \label{eq:KS}
\end{equation}
where $\epsilon^{\mu\nu\rho\sigma}$ is the four-dimensional Levi-Civita tensor and $m$ is a mass parameter. Integrating out
the four-form in eq.~\eqref{eq:KS} gives $V=\frac12m^2\phi^2$ on a given flux branch, protected by the three-form gauge
symmetry~\cite{Kaloper:2008fb}; the three-form does not couple to the CFT. Corrections from higher-dimension operators can
flatten the potential at large field values \cite{Kaloper:2011jz,Dong:2010in}, and monodromy constructions in string theory give monomial
potentials with various powers \cite{Silverstein:2008sg,McAllister:2008hb,McAllister:2014mpa}, including powers larger
than 2 \cite{McAllister:2014mpa}. We therefore consider
\begin{equation}
 V(\phi)=\frac{m^2\phi_c^2}{p}\Big[\Big(1+\frac{\phi^2}{\phi_c^2}\Big)^{p/2}-1\Big],\label{eq:Vflat}
\end{equation}
where $p$ is the power of the potential at large field and $\phi_c$ is the field value at which the change between the two regimes
takes place. It is exactly $\frac12m^2\phi^2$ for $p=2$, our baseline, quadratic for $\phi\ll\phi_c$ and $\propto\phi^p$ for
$\phi\gg\phi_c$. For $p=1$ it is, up to an additive constant, the NS5-brane axion monodromy potential
$V\propto\sqrt{\phi_c^2+\phi^2}$ of ref.~\cite{McAllister:2008hb}, quadratic at small field and linear at large field.
For $p=2/3$ it has the two limits of the D4-brane monodromy potential of ref.~\cite{Silverstein:2008sg}, quadratic near the
origin and $\propto\phi^{2/3}$ at large field, a power also reached by flattening \cite{Dong:2010in}; that potential is
known as a function of the canonical field only numerically, and eq.~\eqref{eq:Vflat} interpolates between the same
limits. For $p=3$ we use eq.~\eqref{eq:Vflat} as a phenomenological interpolation between the quadratic Kaloper--Sorbo
potential at small field and the steeper power laws of ref.~\cite{McAllister:2014mpa}. We study $p=2$, the flattened cases $p=1$ and $2/3$, and the steeper case
$p=3$.

\subsection{Bath thermodynamics and charge}
\label{sec:bath}

With $\kappa_h=2\pi T$, eq.~\eqref{eq:rhon} gives the equation of state of the bath, its charge density $n$, its chemical potential $\mu$ and
the ratio $\chi$ between the two, which is the charge susceptibility for $q\to0$,
\begin{align}
 \rho_r=3p_r&=\frac{3\pi^2}{8}N_c^2T^4\,\frac{1+2q^2}{(1-q^2)^4}, \label{eq:eos} \\
 n&=\frac{\sqrt3\pi}{2}\frac{N_c^2}{r_J}\,\frac{qT^3}{(1-q^2)^3},\label{eq:n}\\
 \mu&=\frac{\sqrt3\pi\,r_J\,qT}{1-q^2},\label{eq:mu} \\
 \chi\equiv\frac n\mu&=\frac{N_c^2T^2}{2r_J^2(1-q^2)^2},\label{eq:chi}
\end{align}
which satisfies $n=\partial p_r/\partial\mu|_T$ and $\rho_r+p_r=Ts+\mu n$, with $s$ the entropy density. At $q=0$ the
bath is a conformal plasma with $g_{\rm eff}=45N_c^2/4$ effective degrees of freedom and $\rho_r=(\pi^2/30)g_{\rm eff}T^4$.
The ratio $n/\rho_r^{3/4}$ depends only on $q$ and is monotonic, so $(\rho_r,n)$ determine $(T,q)$ uniquely.

The dissipation is controlled by the rate at which the source violates the $U(1)$ charge. Now, we take $D\equiv\nabla_\mu J^\mu$ as
the charge-violation rate per unit volume. Then, the Ward identity of the deformed theory~\eqref{eq:deltaL} expresses $D$ in
terms of the products $S_\Ocal\Ocal$ and $S_\Ocal^*\Ocal^\dagger$. After the gauge transformation of
section~\ref{sec:inflaton}, the source rotates as $S_\Ocal e^{-i\mu_0t}$, while in the bath, at chemical potential $\mu$,
the charged operator evolves with the frequency shifted by $\mu$ and, therefore,  the source drives $\Ocal$ at the detuning
$\dmu=\mu_0-\mu$. To second order in $S_\Ocal$, the expectation value of $D$ then follows from linear response (Fermi's
golden rule): it is the difference between the rates at which quanta of $\Ocal$ of frequency $\dmu$ are absorbed and
emitted by the bath, i.e.\ $|S_\Ocal|^2$ times the spectral density $\Acal_\Ocal(\omega)=-2\,{\rm Im}\,G^R_{\Ocal\Ocal^\dagger}(\omega)$ at
$\omega=\dmu$, where $G^R_{\Ocal\Ocal^\dagger}(\omega)$ is the retarded correlator of $\Ocal$ and $\Ocal^\dagger$ at frequency $\omega$ and zero spatial momentum~\cite{Son:2002sd}:
\begin{equation}
 D=|S_\Ocal|^2\,\Acal_\Ocal(\omega=\dmu;T,\mu),\qquad\Acal_\Ocal=T^{2\Delta_\Ocal-4}\,
 a_\Delta\Big(\frac\dmu T,\frac\mu T\Big).\label{eq:D}
\end{equation}
The second relation follows from conformal invariance: the bath has no other scales than $T$ and $\mu$, so $a_\Delta$ is the dimensionless spectral density of an operator of dimension
$\Delta_\Ocal=\Delta$, in units of the temperature. In our model $\Delta_\Ocal=3$, and we call this function $a_3$, so that $\Acal_\Ocal=T^2a_3$ and $D=|S_\Ocal|^2T^2a_3$. We compute $a_3$ numerically in appendix~\ref{app:holo}, where we also obtain the decay rate $\gamma_{\rm QNM}(q)$ and the onset $q_c$ of the hairy phase that enter the consistency
conditions of section~\ref{sec:conditions}. Equation~\eqref{eq:D} is the
boundary form of the charge-violation rate that SX obtain from the flux of the bulk Higgs through the
horizon~\cite{Sundrum:2026jsb}; we have checked that the two expressions coincide identically on the steady state
(see appendix~\ref{app:holo}). In the steady state, the charge and energy balance read $3Hn=D$ and $4H\rho_r=\mu_0D$ (since
the energy injected per unit charge violated is $\dot\phi/F=\mu_0$), and comparing with
eqs.~\eqref{eq:gammab}--\eqref{eq:balance} we find, exactly at leading order in $\alpha$,
\begin{align}
 \mu_0&=\frac{4\rho_r}{3n}=\frac{\pi r_J}{\sqrt3}\frac{1+2q^2}{q(1-q^2)}\,T,  \label{eq:mu0}
\\
\dmu&=\Sigma\mu_0=\frac{\pi r_J}{\sqrt3\,q}\,T,
\label{eq:dmu}\\
 \gamma_b&=\frac{\Gamma_\Ocal\Sigma}{F^2}, \qquad \Gamma_\Ocal\equiv\frac{D}{\dmu}, \qquad
 \Gamma_Q\equiv\frac{\Gamma_\Ocal}{\chi}=\frac{9Hq^2}{1-q^2},\label{eq:GammaO}
\end{align}
where $\Gamma_\Ocal$ is the charge-violation rate per unit detuning, $\Gamma_Q$ is the corresponding relaxation rate of the
charge, and
\begin{equation}
 \Sigma=\frac{3H}{3H+\Gamma_Q}=\frac{1-q^2}{1+2q^2}
 \label{eq:Sigma}
\end{equation}
is the factor $\Sigma$ of eq.~\eqref{eq:gammab}. Two features are worth noting. First, the charge screens the drive. Since $D=\Gamma_\Ocal\dmu=\chi\Gamma_Q(\mu_0-\mu)$
and $n=\chi\mu$, the charge equation, $\dot n+3Hn=D$, drives $\mu$, at fixed $T$, towards $\mu=\mu_0\,\Gamma_Q/(3H+\Gamma_Q)$ at the rate $3H+\Gamma_Q$. When
$\Gamma_Q\gtrsim H$, the bath charges up and reduces the friction~\cite{Broadberry:2025ggb}. Since $\Gamma_Q\lesssim H$ for $q\lesssim0.3$, the
charge density relaxes on the Hubble time and must be evolved with its own equation. At the small values of $q$ found at horizon crossing in the
viable region, $q_*\lesssim0.1$, the screening is weak, $\Sigma\ge0.96$. Second, the drive is fast. For the GHPT values~\eqref{eq:rJ}, eqs.~\eqref{eq:mu0} and
\eqref{eq:dmu} give
\begin{equation}
 \frac{\mu_0}T=\frac{\pi\sqrt2\,(1+2q^2)}{q\,(1-q^2)}\ge17.4,\qquad \frac{\dmu}T=\frac{\pi\sqrt2}{q}\ge4.44,
 \label{eq:fast}
\end{equation}
for any $q$, with the minimum of $\mu_0/T$ at $q\simeq0.43$: the source always rotates at a frequency much larger than the temperature. This is what makes the dissipation coefficient of the model simple, as we show next.

\subsection{The dissipation coefficient}
\label{sec:upsilon}

The dissipation coefficient follows from energy conservation. Considering that each unit of charge violated in the bath takes the energy $\mu_0=\dot\phi/F$ 
from the inflaton, then the inflaton loses the energy $\mu_0D$ per unit time and volume, which by definition is $\Up\dot\phi^2$. Therefore,
\begin{equation}
 \Up=\frac{D}{F\dot\phi}.
 \label{eq:Ups}
\end{equation}
On the steady state this is the friction $\gamma_b$ of SX, eq.~\eqref{eq:gammab}.

The rate $D$ is the rate at which the CFT absorbs quanta from a source that rotates with the frequency $\mu_0$; the detuning $\dmu$ in eq.~\eqref{eq:D} is this same frequency
measured from the chemical potential of the bath. Since $\mu_0\gg T$, eq.~\eqref{eq:fast}, the bath absorbs as the vacuum of the CFT does. In the vacuum there is no scale other than
$\mu_0$, and conformal invariance fixes the spectral density of an operator of dimension $\Delta_\Ocal$ to be proportional to $\mu_0^{2\Delta_\Ocal-4}$. For $\Delta_\Ocal=3$ it is
$\Acal_\Ocal=\pi\mu_0^2$ (see appendix~\ref{app:holo}). Then, $D\simeq\pi|S_\Ocal|^2\mu_0^2$, and eq.~\eqref{eq:Ups} gives
\begin{equation}
\Up\simeq\pi\lambda\,\dot\phi,\qquad \lambda=\frac{|S_\Ocal|^2}{F^3}.
 \label{eq:Upsvac}
\end{equation}
This is the dissipation coefficient of the model. It grows linearly with the inflaton velocity, and it depends neither on the temperature nor on the charge of the bath, nor
on the inflaton field. All the microscopic information is contained in the constant $\lambda$. In contrast, the coefficients usually considered in WI have the form
$\Up\propto T^c\phi^b$, with constant powers $c$ and $b$~\cite{Zhang:2009ge,Visinelli:2016rhn,Das:2020lut}.

Equation~\eqref{eq:Upsvac} is written for $\dot\phi>0$. We use this convention, with $\mu_0$, $\mu$ and $q$ positive, throughout the paper. 
There is no loss of generality using this convention, since the
potential~\eqref{eq:Vflat} is even in $\phi$. For $\dot\phi<0$ the source rotates in the opposite direction and the bath acquires the opposite charge. The rate $D$ then changes sign together with
$\dot\phi$, and $\Up=D/(F\dot\phi)$ does not change. The expression valid for both signs is
\begin{equation*}
 \Up\simeq\pi\lambda\,|\dot\phi|\ge0,
\end{equation*}
so that the friction force $\Up\dot\phi$ always opposes the motion of the inflaton. This form requires $|\mu_0|\gg T$, which always holds in the steady state, eq.~\eqref{eq:fast}. In the opposite limit,
$|\mu_0|\ll T$ with a small bath charge, the response of the bath is linear in $\dot\phi$ and $\Up$ tends to a positive constant proportional to $\lambda FT$, so that nothing special happens at $\dot\phi=0$.

Equation~\eqref{eq:Upsvac} has two corrections. The first is due to the temperature and the charge of the bath. The holographic calculation of appendix~\ref{app:holo} shows
that it is below $1\%$ for $q\le0.5$, and it is negligible for the benchmark points studied in section~\ref{sec:results}. The second is due to the finite position of the UV brane, at $1/k$. It multiplies the
friction by a function $f_{\rm b}$ of the ratio
\begin{equation}
 \nu\equiv\frac{|\mu_0|}k=\frac{|\dot\phi|}{kF},\qquad
 \Up=\pi\lambda\,|\dot\phi|\,f_{\rm b}(\nu),\qquad f_{\rm b}(\nu)=\frac2{\pi\nu}\,{\rm Im}\,\frac{H^{(1)}_0(\nu)}{H^{(1)}_1(\nu)},
 \label{eq:fb}
\end{equation}
where $H^{(1)}_{0}$ and $H^{(1)}_{1}$ are the Hankel functions of the first kind. The function $f_{\rm b}$ decreases slowly from $f_{\rm b}(0)=1$ to $f_{\rm b}(0.4)=0.79$ and $f_{\rm b}(1)=0.50$. It is
included in all our numerical results, but eq.~\eqref{eq:Upsvac} already captures the behaviour of the dissipation along the whole evolution.

Two properties of the perturbations follow directly from eq.~\eqref{eq:Upsvac}. First, the friction force $\Up\dot\phi\simeq\pi\lambda\dot\phi^2$ is quadratic in the velocity, so that a small
perturbation $\delta\dot\phi$ feels twice the friction of the background,
\begin{equation}
 \Up_p\equiv\frac{\partial(\Up\dot\phi)}{\partial\dot\phi}\simeq2\Up,\qquad Q_p\equiv\frac{\Up_p}{3H}.
 \label{eq:Upsp}
\end{equation}
The function $f_{\rm b}$ lowers this factor slightly, to 1.7 at the pivot of our benchmarks. Second, a fluctuation of the temperature does not change the friction, so the growing mode
of standard WI is absent.

The fluctuation-dissipation relation of statistical physics implies that friction is accompanied by noise. 
The charge-violating events are independent of each other, and each of them changes the momentum density of the inflaton by $1/F$. The
inflaton is then subject to a shot noise~\cite{deBoer:2008gu,Son:2009vu} of strength $(D/F^2)\coth(\dmu/2T)$, where the last factor, very close to one for $\dmu\gg T$, accounts for the inverse
processes, in which the bath emits. Writing it in the form $2\Up_pT_{\rm eff}$ of the fluctuation--dissipation relation defines the effective temperature
\begin{equation}
 T_{\rm eff}=\frac{D\coth(\dmu/2T)}{2F^2\Up_p}\simeq\frac{|\mu_0|}4=\frac{|\dot\phi|}{4F},
 \label{eq:Teff}
\end{equation}
which is well above the temperature $T$ of the bath, $T_{\rm eff}\ge4.5\,T$ (appendix~\ref{app:holo}). This is the largest difference with respect to standard WI, where the strength of the noise is $2\Up T$. The bath itself has the
temperature $T$, which fixes its equation of state~\eqref{eq:eos}; $T_{\rm eff}$ enters only the noise and the occupation number of the inflaton fluctuations.

\subsection{Background equations}
\label{sec:background}

The response of the CFT to the rotating source also has a real, non-dissipative part. In the bulk, the Higgs field near the UV brane carries the phase $\phi/F$, and its gradient
energy adds to the kinetic energy of the inflaton. In the regime $\mu_0\gg T$ this contribution depends only on $X\equiv-\partial_\mu\phi\,\partial^\mu\phi$, which is $\dot\phi^2$ on the
background, and the Lagrangian density of the inflaton becomes $P(X)-V(\phi)$ with
\begin{equation}
 P(X)=\frac X2\,\big[1+\lambda F\,h(\nu)\big],\qquad \nu=\frac{\sqrt X}{kF},\qquad
 h(\nu)=\frac2\nu\,{\rm Re}\,\frac{H^{(1)}_0(\nu)}{H^{(1)}_1(\nu)},
 \label{eq:PX}
\end{equation}
as derived in appendix~\ref{app:holo}. For $\nu\ll1$ the function $h$ is a logarithm, $h\simeq\ln(k^2/\mu_0^2)+2\ln2-2\gamma_E$ 
and $\gamma_E$ is the Euler's constant. Lagrangians of this form are those of
k-essence~\cite{ArmendarizPicon:1999rj,Garriga:1999vw}. We denote by
\begin{equation}
 Z_s\equiv2\,\frac{dP}{dX}=1+\lambda F\Big(h+\frac\nu2\frac{dh}{d\nu}\Big),\qquad
 Z_t\equiv\frac{d(Z_s\dot\phi)}{d\dot\phi}=Z_s+\nu\frac{dZ_s}{d\nu}
 \label{eq:Z}
\end{equation}
the coefficients of the gradient term and of the second time derivative of the inflaton fluctuations. For $\lambda F\ll1$ both are equal to one.

Energy and charge conservation and the inflaton equation of motion then give the closed system of background equations
\begin{align}
 \frac{d}{dt}(Z_s\dot\phi)+3HZ_s\dot\phi+V'(\phi)&=-\Up\dot\phi,\label{eq:bg1}\\
 \dot\rho_r+4H\rho_r&=\Up\dot\phi^2,\label{eq:bg2}\\
 \dot n+3Hn&=D=F\Up\dot\phi,\label{eq:bg3}\\
 3H^2\Mp^2&=\big(Z_s\dot\phi^2-P\big)+V(\phi)+\rho_r,\label{eq:bg4}
\end{align}
where $Z_s\dot\phi^2-P$ is the kinetic energy density of the inflaton, $\dot\phi^2/2$ for $\lambda F\ll1$. Note that the temperature $T$, charge
parameter $q$ and chemical potential $\mu$ are obtained from $(\rho_r,n)$ with
eqs.~\eqref{eq:eos}--\eqref{eq:mu}. Equations~\eqref{eq:bg1} and \eqref{eq:bg2} have the familiar form of those in WI, while eq.~\eqref{eq:bg3} is new: 
the bath carries a dynamical charge.
In the strong dissipative regime $\Up\gg3HZ_s$, and the correction to the kinetic term has little effect on the background, but it can affect the perturbations.

The entropy production is always positive. From $\rho_r+p_r=Ts+\mu n$ and eqs.~\eqref{eq:bg2} and \eqref{eq:bg3}, 
with $\Up\dot\phi^2=\mu_0D$, the entropy density of the bath obeys
\begin{equation*}
 T(\dot s+3Hs)=(\mu_0-\mu)D=|S_\Ocal|^2f_{\rm b}(\nu)\,\dmu\,\Acal_\Ocal(\dmu)\ge0,
\end{equation*}
since $f_{\rm b}>0$ and the spectral density $\Acal_\Ocal(\dmu)$ has the sign of its argument (see appendix~\ref{app:holo}). 
This holds for any sign of $\dot\phi$ and does not rely on the slow-roll approximation. The power
transferred from the inflaton to the bath is $\mu_0D$. It is positive when $\dmu$ has the sign of $\mu_0$, which is the case in the steady state, where $\dmu=\Sigma\mu_0$ with $0<\Sigma\le1$,
eq.~\eqref{eq:dmu}. During inflation the energy therefore always flows from the inflaton to the bath. A fraction $\Sigma$ of it is converted into heat, and the rest is stored as the chemical energy of the charge.

A constant kinetic term on the brane, $\frac12Z_0X$ instead of $\frac12X$, would not be a new parameter. It is absorbed by the redefinitions $\phi\to\phi/\sqrt{Z_0}$ and $F\to F/\sqrt{Z_0}$, with the
potential written in terms of the new field, under which $\mu_0=\dot\phi/F$ is invariant. Its only effect is to change the value of $k/F$.

Inflation lasts while the slow-roll parameter $\epsilon_H\equiv-\dot H/H^2$ is smaller than one. In the slow-roll
approximation, neglecting $\ddot\phi$, $\dot\rho_r$ and $\dot n$, we obtain, at each $\phi$, three algebraic equations
for $(\dot\phi,T,q)$,
\begin{equation}
 \dot\phi=F\mu_0(T,q),\qquad 3Hn(T,q)=D,\qquad(3HZ_s+\Up)\dot\phi=-V'(\phi),\label{eq:sr}
\end{equation}
with $\mu_0(T,q)$ given by eq.~\eqref{eq:mu0}. They define the slow-roll steady state and are used to set the initial
conditions in the numerical study.

\subsection{Primordial perturbations}
\label{sec:pert}

The perturbation equations are those of WI~\cite{Graham:2009bf,Bastero-Gil:2014jsa,Rodrigues:2025neh}, written for the
inflaton fluctuation $\delta\phi$, the radiation energy density and momentum perturbations $\delta\rho_r$ and $\Psi_r$
and the metric perturbations in the spatially flat gauge, extended by the charge perturbation $\delta n$.
They are given
in full in appendix~\ref{app:pert}. The differences with respect to standard WI are the following:
\begin{enumerate}[label=(\alph*),leftmargin=*]
 \item the friction on $\delta\dot\phi$ is $\Up_p$, eq.~\eqref{eq:Upsp}, rather than $\Up$, with $\Up_p/\Up\simeq1.7$--2;
 \item the friction does not respond to the temperature. The response of the friction to the perturbations of the bath, 
denoted by $B$ in appendix~\ref{app:pert}, vanishes
       identically for $\Up=\pi\lambda\dot\phi f_{\rm b}$, and the positive feedback between the radiation fluctuations and the friction that produces the growing mode of
       standard WI~\cite{Graham:2009bf,Bastero-Gil:2014jsa} is absent;
 \item the noise has strength $2\Up_pT_{\rm eff}$ and enters the inflaton, the radiation and the charge equations as a
       single, fully correlated source that conserves energy and charge;
 \item the gradient term of the inflaton is multiplied by $Z_s$, eq.~\eqref{eq:Z}. The fluctuations are overdamped and freeze 
when $Z_sk^2/a^2\simeq\Up_pH$, where $a$ is the scale factor and $k$ the comoving
       wavenumber\footnote{Here and in what follows, $k$ in $k/a$, $k/aH$, $P_\Rcal(k)$ and $k_*$ denotes a comoving wavenumber.
It should not be confused with the AdS curvature scale $k=F$ of the holographic sector, as in $\nu=\mu_0/k$.}. This
       lowers the spectrum by a factor $Z_s^{-3/2}$;
 \item the charge introduces an entropy mode $\delta(n/s)$, with $s$ the entropy density, that relaxes at a rate of order $H$.
\end{enumerate}

The relaxation rate of the inflaton fluctuations at wavenumbers small compared with $T$ is $\Gamma_\phi\simeq\Up_p$, and
$\Up_p\gg H$ in the whole viable region, so the inflaton is thermalized at the effective temperature: its initial state
has the Bose--Einstein occupation $n_{\rm BE}(H/T_{\rm eff})$, with $n_{\rm BE}(z)=1/(e^z-1)$, as in the thermal case of
standard WI~\cite{Ramos:2013nsa}. 

Finally, the power spectrum $P_\Rcal(k)$ of the comoving curvature perturbation $\Rcal$, as a function of the comoving
wavenumber $k$, is obtained by solving these
equations numerically for each mode, as in WI2easy~\cite{Rodrigues:2025neh}; the initial conditions and the numerical
method are described in appendices~\ref{app:pert} and \ref{app:numerics}. The bath changes the tensor spectrum only at the 1\% level, as discussed in
section~\ref{sec:obs}, and we use its vacuum form,
$P_T=2H_*^2/(\pi^2\Mp^2)$, where a star denotes the horizon crossing of the pivot scale $k_*=0.05\,{\rm Mpc}^{-1}$. The scalar spectral index, its running
and the tensor-to-scalar ratio are defined as usual, respectively, by
\begin{equation}
 n_s-1=\frac{d\ln P_\Rcal}{d\ln k},\qquad \alpha_s=\frac{dn_s}{d\ln k},\qquad r=\frac{P_T}{P_\Rcal},
 \label{eq:nsdef}
\end{equation}
with all of them evaluated at the pivot scale $k=k_*$ corresponding to modes crossing the Hubble radius.

\subsection{Consistency conditions}
\label{sec:conditions}

The holographic input of section~\ref{sec:bath} is used at leading order in $\alpha$ and in the source $S_\Ocal$, and
the bath is assumed to respond locally in time. Each of these approximations has its own expansion parameter, which
estimates the relative size of the first neglected correction compared with the term kept. We impose one uniform
criterion on all of them: \emph{the expansion parameter, or the first correction itself where its coefficient is known,
must not exceed 10\%}. The value of 10\% is our choice rather than a sharp limit, since the approximations lose accuracy
gradually as the expansion parameters grow, but it is a reasonable one: for coefficients of order one, the leading-order
results hold to about 10\%, and the next corrections, typically of second order in the expansion parameter, are only of
order 1\%. A much larger value would not justify keeping the leading order alone, while a much smaller one would discard
points where it is still a good description. The coefficient of the first correction is known for conditions (C2) and (C4) below, which are
therefore conditions on the correction itself. For (C1) and (C5) it has not been computed, and the conditions are on
the expansion parameters, assuming coefficients of order one; how good this assumption is was discussed in
section~\ref{sec:thermal}, item (iii), and we return to it in section~\ref{sec:after}. The 10\% value affects the boundaries of the viable region
mainly through (C5), since at given $q$ the smallest $T/H$ allowed by this condition is inversely proportional to this value. The resulting
conditions are imposed at every time from the horizon crossing of the pivot scale to the end of inflation,
$\epsilon_H=1$:
\begin{enumerate}[label=(C\arabic*),leftmargin=*]
 \item \emph{Expansion in $\alpha$.} The SX steady state is a solution to first order in $\alpha$
       (section~\ref{sec:SX}): $\alpha=H/(2\pi T)\le0.1$, eq.~\eqref{eq:alpha}, i.e.\ $T/H\ge1.6$.
 \item \emph{Linear Higgs.} The source is treated to leading order (section~\ref{sec:thermal}, item (v)). The horizon
       value $\eta_h$ of the GHPT scalar follows from $M_h^2/k^2=36\alpha q^2$ and the normalization of
       section~\ref{sec:topdown}, $\eta_h^2=12\,\alpha q^2$. Since the scalar enters the action~\eqref{eq:ghpt} through
       $\sinh^2\eta=\eta^2(1+\eta^2/3+\dots)$, the first nonlinear correction is $\eta_h^2/3\le0.1$, i.e.\
       $\alpha q^2\le0.025$.
 \item \emph{Away from the hairy phase.} The linear response to $S_\Ocal$ diverges at the onset of the hairy phase
       (section~\ref{sec:topdown}). We require a temperature at least 10\% above the onset, $T\ge1.1\,T_c(\mu)$, i.e.\
       $q\le0.802$.
 \item \emph{UV brane in the AdS region.} The bath is described by the black brane only if the UV brane lies in the
       asymptotically AdS region. In the coordinates of appendix~\ref{app:holo} the brane sits at
       $u_{\rm uv}=z_{\rm uv}/z_h=\pi T/[(1-q^2)k]$, with $z_h$ the position of the horizon, where the blackening factor $f$ of eq.~\eqref{eq:scalarODE} differs
       from its AdS value by $(1+2q^2)u_{\rm uv}^4$ at leading order. We require $(1+2q^2)(\pi T/((1-q^2)k))^4\le0.1$,
       i.e.\ $k/T\gtrsim6$ at $q=0$ and $\gtrsim19$ at $q=0.8$.
 \item \emph{Local equilibrium and Markovian response.} The bath relaxes fast compared with the expansion
       (section~\ref{sec:thermal}, items (ii) and (iii)): $H\le0.1\,\gamma_{\rm QNM}(q)$, and the background changes
       slowly on the relaxation time, $(H/\gamma_{\rm QNM})|d\ln Y/dN|\le0.1$ for $Y=T,q,\dot\phi$. The first part
       requires $T/H\ge1.8$ at $q=0$ and $T/H\ge5$ at $q=0.5$, and it is stronger than (C1) for every $q$. It also makes
       the noise white on the scales of interest (appendix~\ref{app:pert}).
 \item \emph{Inflaton initial state.} The inflaton fluctuations start in the thermal state of section~\ref{sec:pert} if
       $\Gamma_\phi\ge H$ and in the Bunch--Davies state otherwise. This is a choice dictated by the dynamics rather than
       a restriction on the parameters; in the viable region the thermal state applies throughout.
 \item \emph{Slow roll and classical gravity dual.} Inflation lasts until $\epsilon_H=1$, with $\epsilon_H<1$ before.
       The holographic input is computed in classical two-derivative supergravity, which requires two conditions on
       the dual CFT. First, $N_c\gg1$, so that quantum (string-loop) corrections, of relative order $1/N_c^2$, are
       negligible. With RS2 gravity, eq.~\eqref{eq:RS2}, this is the same as $k=F\ll\Mp$, and the bulk curvature in units of the five-dimensional Planck mass $M_5$, with $M_5^3=1/\kappa_5$, is
       $(k/M_5)^3=4\pi^2/N_c^2$; in the viable band $N_c\gtrsim10^4$. Second, a large 't~Hooft coupling
       $\lambda_{\rm tH}\equiv g_{\rm YM}^2N_c\gg1$ of the dual gauge theory, with $g_{\rm YM}$ its gauge coupling, i.e.\ an AdS radius large in units of the string length
       $\sqrt{\alpha'}$, $L^4/\alpha'^2\sim\lambda_{\rm tH}$, so that the higher-derivative ($\alpha'$) corrections to the supergravity
       action are negligible; for $\mathcal N=4$ super-Yang--Mills theory the first of them changes the thermodynamics
       at relative order $\lambda_{\rm tH}^{-3/2}$~\cite{Gubser:1998nz}. Our results do not depend on
       $\lambda_{\rm tH}$ at leading order, so this condition adds no constraint on the parameters $F$, $\lambda$ and the potential.
 \item \emph{Drive frequency below the cutoff.} The bath is driven at the frequency $\mu_0=\dot\phi/F$, which must lie below the cutoff of the CFT, $\mu_0<k$, i.e.\ $\nu<1$. We do not
       expand in $\nu$, and the 10\% criterion does not apply: the finite position of the UV brane is included exactly in the friction, eq.~\eqref{eq:fb}, and in the kinetic function,
       eq.~\eqref{eq:PX}. We assume that there are no additional operators localized on the brane. Their effects would be of relative order $\nu^2$, and our predictions are therefore
       most reliable for $\nu\lesssim0.5$, which includes all the benchmarks. Since $\mu_0$ decreases during inflation, it is enough to impose the condition at the horizon crossing of the
       pivot scale.
\end{enumerate}

\section{Results}
\label{sec:results}

\subsection{The strong dissipative regime}\label{sec:scaling}

Before presenting the numerical results and the comparison with the CMB data, it is useful to derive approximate solutions. 
We use the simple form~\eqref{eq:Upsvac}, $\Up=\pi\lambda\dot\phi$, with
$q\ll1$, and take $Q\gg Z_s$, so that the slow-roll equation is $\Up\dot\phi=-V'$. With $k=F$, eqs.~\eqref{eq:sr} and \eqref{eq:RS2} give,
 in units $\Mp=1$,
\begin{align}
 Q&\simeq\Big(\frac{\pi\lambda}{3}\frac{|V'|}{V}\Big)^{1/2},\label{eq:Qvac}\\
 \frac TH&\simeq\frac{1}{Q^{1/4}}\Big(\frac{F\,|V'|}{6\pi^2H^3}\Big)^{1/2},\qquad
 q^2\simeq\frac{3HF^3Q^{3/2}}{|V'|},\label{eq:THvac}\\
 P_\Rcal&\simeq\Big(\frac{H^2}{2\pi\dot\phi}\Big)^2\frac{\sqrt{3\pi Q_p}}{Z_s^{3/2}}\,\frac{T_{\rm eff}}H,\label{eq:Pvac}
\end{align}
where the last equation is the standard strong-dissipation spectrum of WI~\cite{Graham:2009bf,Bastero-Gil:2014jsa} with $T\to T_{\rm eff}$, $Q\to Q_p$ and the factor $Z_s^{-3/2}$ of
section~\ref{sec:pert}. Three consequences follow, all confirmed by our full numerical solutions:
\begin{enumerate}[leftmargin=*]
 \item $Q$ depends only on $\lambda$ and on the logarithmic slope of the potential, eq.~\eqref{eq:Qvac}; it does not
       depend on $F$, $m$ or $N_c$. Equation~\eqref{eq:Qvac} overestimates the numerical $Q_*$ of our benchmarks by about 15\%, since the factor $f_{\rm b}$ is not included.
 \item $T/H\propto\sqrt{F/H}$, eq.~\eqref{eq:THvac}: a warm pivot requires a coupling scale well above the Hubble scale,
       i.e.\ a low inflation scale at given $F$.
 \item For $V\propto|\phi|^p$, these equations give $\dot\phi\propto|\phi|^{(p-1)/2}$ and $N\propto|\phi|^{3/2}$, and the spectral tilt is
       \begin{equation}
        n_s-1\simeq-\frac{2p+\tfrac12}{3N_*}-\frac{p-1}{2N_*}\,\frac{Z_{s*}-Z_{t*}}{Z_{s*}},
        \label{eq:nsvac}
       \end{equation}
       where $N_*$ is the number of e-folds between the horizon crossing of the pivot scale and the end of inflation. The first term does not depend on $\lambda$, $F$ or $m$. The second one is the
       running of $Z_s$ as $\mu_0$ decreases during inflation. It vanishes for $\lambda F\ll1$ and makes the spectrum redder for $p>1$. Where the potential is not a pure
       power law, $p$ is replaced by the local slope $p_{\rm eff}=d\ln V/d\ln|\phi|$ at the pivot.
\end{enumerate}
The first term of eq.~\eqref{eq:nsvac} should be contrasted with the result of cold slow-roll inflation, 
$n_s-1=-(p+2)/(2N_*)$: in the strong regime of this model the spectrum depends more strongly on the steepness of the
potential. For our benchmarks with $p=2$, eq.~\eqref{eq:nsvac} reproduces the numerical $n_s$ to about $10^{-3}$.

In the strong regime the inflaton ends close to the minimum of the potential, and the field excursion between the horizon crossing of the pivot scale and the end of inflation,
$\Delta\phi\equiv|\phi_*-\phi_{\rm end}|$, follows from $N\propto|\phi|^{3/2}$. For $p=2$,
\begin{equation}
 \Delta\phi\simeq|\phi_*|\simeq\Big[\frac{3N_*}{(2\pi\lambda/3)^{1/2}}\Big]^{2/3}\Mp.
 \label{eq:dphi}
\end{equation}
It decreases as the dissipation grows, $\Delta\phi\propto\lambda^{-1/3}$, and it is sub-Planckian for
$\lambda\gtrsim1.3\times10^4\,\Mp^{-1}$, which corresponds to $Q_*\gtrsim145$ for $p=2$ and to $Q_*\gtrsim130$ for $p=1$. Equation~\eqref{eq:dphi} reproduces the numerical $\Delta\phi$ of our benchmarks to better than 2\%.

\subsection{Background dynamics}
\label{sec:bgdyn}

To illustrate the dynamics, we choose three benchmark points, B1, B2 and B3, given in table~\ref{tab:bench}. 
They are chosen in the strong dissipative regime, $Q_*\simeq150$, 190 and 290, where the
field excursion is sub-Planckian. B1 and B2 have the quadratic potential, $p=2$, and B3 the potential that is linear at large field, $p=1$. For each point the mass $m$ is fixed
by the amplitude of the scalar spectrum, $A_s\equiv P_\Rcal(k_*)=2.1\times10^{-9}$ at $k_*=0.05\,{\rm Mpc}^{-1}$, and the
number of e-folds $N_*$ by the CMB condition discussed in section~\ref{sec:obs}. All three benchmarks satisfy every condition of
section~\ref{sec:conditions}. Along their full numerical solutions, from the horizon crossing of the pivot scale to the
end of inflation, the dissipation coefficient is $\pi\lambda\dot\phi f_{\rm b}(\nu)$, eq.~\eqref{eq:fb}, to better than $10^{-4}$. The factor $f_{\rm b}$ grows from 0.8 at the pivot to 0.99 at the end of
inflation, so the simple form $\Up\simeq\pi\lambda\dot\phi$ holds to 20\% at the pivot and becomes more accurate as inflation proceeds.

\begin{table}[!htb]
\centering\small
\caption{Benchmark points, with $k=F$ and $\phi_c=\Mp$.}\label{tab:bench}
\begin{tabular}{lccc}
\toprule
 & B1 & B2 & B3\\
\midrule
$p$ & 2 & 2 & 1\\
$F=k$ [$\Mp$] & $6\times10^{-5}$ & $5\times10^{-5}$ & $4\times10^{-5}$\\
$\lambda=|S_\Ocal|^2/F^3$ [$\Mp^{-1}$] & $1.35\times10^4$ & $2\times10^4$ & $4\times10^4$\\
$\lambda F=|S_\Ocal|^2/F^2$ & 0.81 & 1.0 & 1.6\\
$N_c$ & $1.5\times10^5$ & $1.8\times10^5$ & $2.2\times10^5$\\
$m$ [GeV] & $6.1\times10^{11}$ & $5.8\times10^{11}$ & $6.7\times10^{11}$\\
$N_*$ & 54.8 & 54.7 & 54.6\\
$V_*^{1/4}$ [GeV] & $1.0\times10^{15}$ & $9.5\times10^{14}$ & $8.8\times10^{14}$\\
$H_*$ [GeV] & $2.6\times10^{11}$ & $2.1\times10^{11}$ & $1.8\times10^{11}$\\
$T_*$ [GeV] & $5.5\times10^{11}$ & $4.6\times10^{11}$ & $3.7\times10^{11}$\\
$Q_*$ & 147 & 189 & 288\\
$T_*/H_*$ & 2.13 & 2.13 & 2.00\\
$q_*$ & 0.044 & 0.041 & 0.041\\
$T_{\rm eff}/T$ at the pivot & 29.9 & 32.2 & 32.9\\
$\nu_*=\mu_{0*}/k$ & 0.38 & 0.41 & 0.41\\
$Z_{s*}$, $Z_{t*}$ & 1.93, 0.66 & 2.04, 0.55 & 2.62, 0.27\\
$T/H$, $q$, $Q$ at the end & 30, 0.15, 670 & 30, 0.15, 870 & 28, 0.14, $1.4\times10^3$\\
$|\phi_*|$, $\Delta\phi$ [$\Mp$] & 1.02, 0.99 & 0.90, 0.87 & 0.71, 0.69\\
$n_s$ & 0.9657 & 0.9647 & 0.9689\\
$\alpha_s$ & $-6.1\times10^{-4}$ & $-6.3\times10^{-4}$ & $-6.5\times10^{-4}$\\
$r$ & $1.1\times10^{-6}$ & $7.5\times10^{-7}$ & $5.5\times10^{-7}$\\
\bottomrule
\end{tabular}
\end{table}

\begin{figure}[!htb]
\centering
\begin{subfigure}[t]{0.32\textwidth}\centering
 \includegraphics[width=\textwidth]{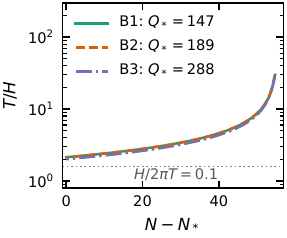}\caption{}\label{fig:bgTHa}
\end{subfigure}\hfill
\begin{subfigure}[t]{0.32\textwidth}\centering
 \includegraphics[width=\textwidth]{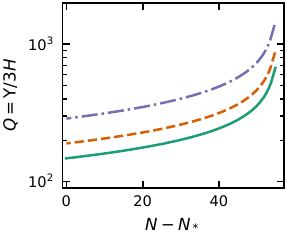}\caption{}\label{fig:bgTHb}
\end{subfigure}\hfill
\begin{subfigure}[t]{0.32\textwidth}\centering
 \includegraphics[width=\textwidth]{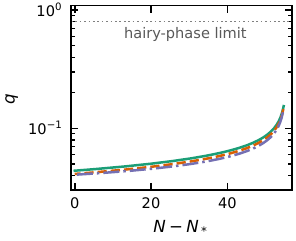}\caption{}\label{fig:bgTHc}
\end{subfigure}
\caption{Background evolution for the benchmarks of table~\ref{tab:bench} (B1 solid, B2 dashed, B3 dash-dotted lines),
as functions of the number of e-folds after the horizon crossing of the pivot scale, $N-N_*$, from 0 to the end of
inflation: (a) $T/H$, (b) $Q=\Up/3H$,
(c) charge parameter $q$ of the bath. The dotted lines show $H/2\pi T=0.1$, the limit of condition (C1), in panel (a),
and $q=0.802$, the limit of condition (C3), in panel (c).}
\label{fig:bgTH}
\end{figure}

Figure~\ref{fig:bgTH} shows the evolution of $T/H$, $Q$ and the charge parameter $q$ from the horizon crossing of the
pivot scale to the end of inflation. The ratio $T/H$ starts at about 2 and grows by an order of magnitude towards the end
of inflation, as $H$ decreases while the bath temperature changes slowly (figure~\ref{fig:bgTHa}). The dissipation ratio
$Q$ grows by a factor of about 5 in the same interval (figure~\ref{fig:bgTHb}), in agreement with eq.~\eqref{eq:Qvac}. 
The charge parameter remains small, $q\le0.15$, and grows by a factor of about 3,
mostly in the last few e-folds (figure~\ref{fig:bgTHc}). It stays well below the limit set by the hairy phase, $q=0.802$. 
The most restrictive condition is (C5) at the pivot: all three benchmarks lie within 10\% of its limit.

\begin{figure}[!htb]
\centering
\begin{subfigure}[t]{0.32\textwidth}\centering
 \includegraphics[width=\textwidth]{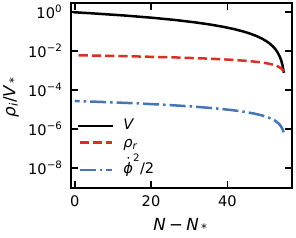}\caption{B1, $Q_*=147$}\label{fig:bgrhoa}
\end{subfigure}\hfill
\begin{subfigure}[t]{0.32\textwidth}\centering
 \includegraphics[width=\textwidth]{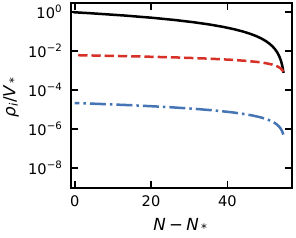}\caption{B2, $Q_*=189$}\label{fig:bgrhob}
\end{subfigure}\hfill
\begin{subfigure}[t]{0.32\textwidth}\centering
 \includegraphics[width=\textwidth]{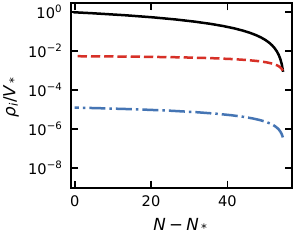}\caption{B3, $Q_*=288$}\label{fig:bgrhoc}
\end{subfigure}
\caption{Energy densities for the benchmarks of table~\ref{tab:bench}: potential $V$ (solid), bath energy density
$\rho_r$ (dashed) and $\dot\phi^2/2$ (dash-dotted), normalized to the potential at the pivot,
$V_*$, as functions of the number of e-folds after the horizon crossing of the pivot scale, $N-N_*$, from 0 to the end
of inflation.}\label{fig:bgrho}
\end{figure}

Figure~\ref{fig:bgrho} shows the energy densities. The potential dominates until the end of inflation, while the
radiation energy density remains almost constant, $\rho_r\simeq6\times10^{-3}V_*$, during most of inflation: the bath is
in a steady state in which the energy produced by dissipation balances the dilution, $4H\rho_r\simeq\Up\dot\phi^2$. This balance gives $\rho_r/(\dot\phi^2/2)=3Q/2$, so the radiation exceeds $\dot\phi^2/2$
by a factor of 220 for B1 to 430 for B3 at the pivot, as seen in figures~\ref{fig:bgrhoa}--\ref{fig:bgrhoc}.
Inflation ends when the radiation energy density becomes comparable to the potential, $\rho_r\simeq V$ at $\epsilon_H=1$,
and the universe enters radiation domination without a separate reheating phase.

\subsection{Parameter space}\label{sec:scan}

\begin{figure}[!htb]
\centering
\begin{subfigure}[t]{0.43\textwidth}\centering
 \includegraphics[width=\textwidth]{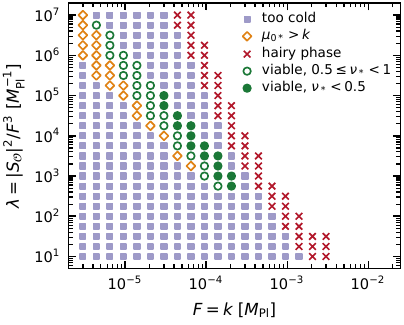}\caption{$p=2$}\label{fig:scana}
\end{subfigure}\hfill
\begin{subfigure}[t]{0.43\textwidth}\centering
 \includegraphics[width=\textwidth]{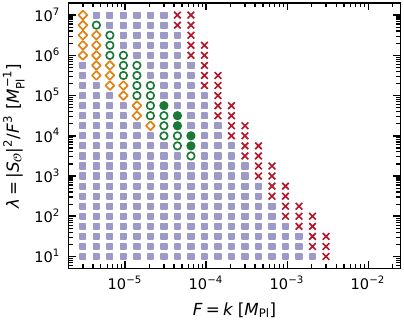}\caption{$p=1$}\label{fig:scanb}
\end{subfigure}\\[4pt]
\begin{subfigure}[t]{0.43\textwidth}\centering
 \includegraphics[width=\textwidth]{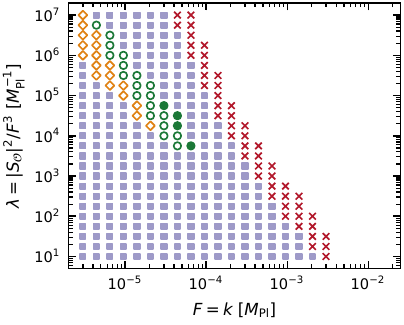}\caption{$p=2/3$}\label{fig:scanc}
\end{subfigure}\hfill
\begin{subfigure}[t]{0.43\textwidth}\centering
 \includegraphics[width=\textwidth]{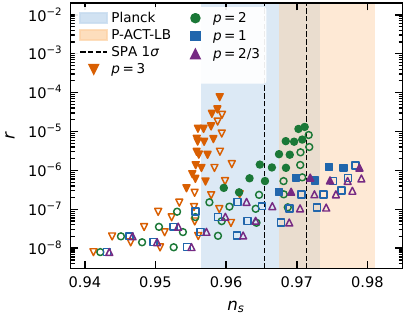}\caption{$n_s$ and $r$ of the viable points}\label{fig:scand}
\end{subfigure}
\caption{Scans with the full equations for $k=F$ and $\phi_c=\Mp$. (a)--(c) Outcome at
each point of the $(F,\lambda)$ plane for $p=2$, 1 and $2/3$: all conditions satisfied (``viable''; filled circles for $\nu_*<0.5$, open circles for $0.5\le\nu_*<1$); pivot too
cold for (C1) or (C5) (squares); drive frequency above the cutoff, (C8) (diamonds); hairy phase reached before radiation domination (crosses). (d) $n_s$ and $r$ of the viable points, including $p=3$; filled and open
markers as in (a)--(c). Shaded: the 95\% $n_s$ ranges of Planck 2018 and P-ACT-LB; dashed: CMB-SPA 68\%.}\label{fig:scan}
\end{figure}

We have scanned the $(F,\lambda)$ plane with the full background and perturbation equations, with
$F\in[3\times10^{-6},3\times10^{-3}]\,\Mp$ and $\lambda\in[10,10^7]\,\Mp^{-1}$, for $p=2$ and for $p=1$, $2/3$ and 3 in eq.~\eqref{eq:Vflat} with
$\phi_c=\Mp$. At each point $m$ is fixed by the amplitude of the spectrum, $N_*$ by the CMB condition of section~\ref{sec:obs}, and every condition of
section~\ref{sec:conditions} is evaluated along the trajectory. The outcome of each point is shown in figures~\ref{fig:scana}--\ref{fig:scanc}, and the values of $n_s$ and $r$ of
the viable points in figure~\ref{fig:scand}.

At each $F$ the viable points form a band in $\lambda$, i.e.\ in $Q_*$. Below the band the dissipation is weak: $\dot\phi$ is larger, so that the drive frequency exceeds the cutoff, condition (C8), and at still smaller
$\lambda$ the pivot is too cold, condition (C5). Above the band the pivot is again too cold. There, $\lambda F$ is large and $Z_s$ lowers the spectrum, so that a higher inflation scale, and hence a smaller $T/H\propto\sqrt{F/H}$, is
needed to reproduce the observed amplitude. The hairy phase, condition (C3), is reached only at larger values of $F$ and $\lambda$. For $p=2$ the band closes at $F\simeq2\times10^{-4}\,\Mp$, above which the bath is too cold for any $\lambda$, and at
$F\simeq4\times10^{-6}\,\Mp$, below which $\mu_{0*}>k$ whenever the bath is warm enough. For $p=1$ and $2/3$ the upper end is at $F\simeq6\times10^{-5}\,\Mp$. The tightest conditions are therefore (C5) and (C8), while (C2),
(C4) and the adiabaticity part of (C5) have wider margins.

For $k=F$ and $p=2$ we find viable points over a broad range of dissipation, $Q_*\simeq18$--540, over almost one decade in $F$ and two in $\lambda$, if we restrict the results to $\nu_*<0.5$. With $\nu_*<1$ the range is $Q_*\simeq16$--$6\times10^3$.
The temperature is much more constrained, $T_*/H_*\simeq1.9$--2.3, close to the limit set by the relaxation time of the bath. The charge parameter at the pivot is $q_*\simeq0.02$--0.07. Every viable point has
$\Up_p\gg H$, so the inflaton is thermalized, with $T_{\rm eff}/T\simeq20$--100 at the pivot.

Points with $Q_*\lesssim140$ are also viable, but with
$\Delta\phi\gtrsim\Mp$, eq.~\eqref{eq:dphi}. All these results are for $k=F$. We have verified that smaller values of $k$, down to $k\simeq0.7F$, also give viable WI, although the allowed region shrinks as $k$ decreases, because $N_c$ grows and the
bath becomes colder.

\subsection{Number of e-folds and comparison with observations}\label{sec:obs}

\begin{figure}[!htb]
\centering\includegraphics[width=0.7\textwidth]{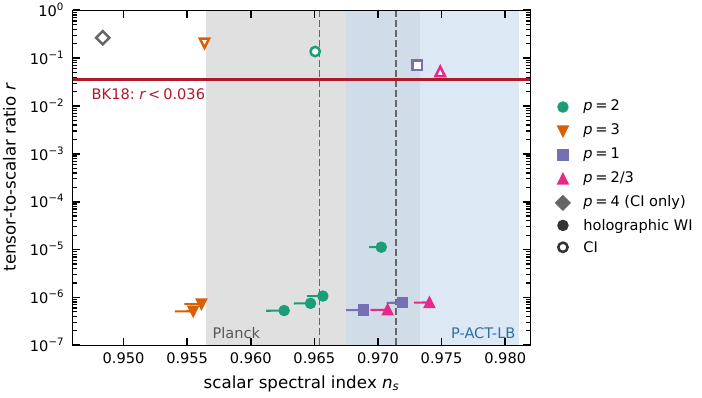}
\caption{The examples of table~\ref{tab:obs} in the $(n_s,r)$ plane. Filled markers: holographic WI with
$N_*$ from eq.~\eqref{eq:Ncmbwi} and $g=106.75$; each segment extends to the value obtained with $g=45N_c^2/4$. Open markers: CI with the same potentials and instant reheating,
including a pure $\phi^4$ potential. Shaded: the 95\% $n_s$ ranges of Planck 2018 (grey) and P-ACT-LB (blue); dashed:
CMB-SPA 68\%; red line: the BK18 bound $r<0.036$.}\label{fig:nsr}
\end{figure}

The predictions depend on the number of e-folds $N_*$ between the horizon crossing of the pivot scale and the end of
inflation, which in turn depends on the post-inflationary expansion. After WI, the bath dominates and no
separate reheating phase is needed. If the universe is radiation dominated from the end of inflation,
\begin{equation}
 N_*=67-\ln\frac{k_*}{a_0H_0}+\frac14\ln\frac{\rho_*^2}{\Mp^4\rho_{\rm end}}-\frac1{12}\ln g,\label{eq:Ncmb}
\end{equation}
with $\rho_*=3H_*^2\Mp^2$ \cite{Planck:2018jri,Liddle:2003as}, where $a_0H_0$ is the comoving Hubble scale today,
$\rho_{\rm end}$ the total energy density at the end of inflation and $g$ the effective number of relativistic degrees of
freedom of the radiation. At $\epsilon_H=1$, however, the inflaton still carries a
sizable fraction of the energy. As in WI2easy \cite{Rodrigues:2025neh}, we therefore continue the background evolution
past the end of inflation until the ratio $w$ of the total pressure to the total energy density reaches $w=0.33$ and
impose entropy conservation from that moment until today,
\begin{equation}
 \frac{H_*}{k_*}\Big(\frac{43}{11g}\Big)^{1/3}\frac{T_0}{T_{\rm reh}}\,e^{-(N_*+\Delta N_{\rm post})}=1,\qquad
 \rho_{\rm reh}=\frac{\pi^2g}{30}T_{\rm reh}^4,\label{eq:Ncmbwi}
\end{equation}
where $\Delta N_{\rm post}$ is the number of e-folds from $\epsilon_H=1$ to $w=0.33$, $\rho_{\rm reh}$ and $T_{\rm reh}$
are the energy density and temperature at that moment, and $T_0$ is the CMB temperature today.
Equation~\eqref{eq:Ncmbwi} is solved iteratively together with the normalization of the spectrum. For all
examples reheating completes in about $\Delta N_{\rm post}\simeq0.65$ e-folds after the end of inflation, with the bath still far
from the hairy phase, $q_{\rm reh}=0.19$--0.34, and $N_*$ is 0.27--0.28 lower than in eq.~\eqref{eq:Ncmb}, which changes the tilt
by $1$--$2\times10^{-4}$ only. The value of the effective number of relativistic degrees of freedom $g$ is less
certain. Our baseline, $g=106.75$, corresponds to a prompt transfer of the bath energy to the Standard Model. The
opposite limit, $g=45N_c^2/4$, corresponds to the CFT itself as the radiation, with an adiabatic transfer of its entropy
to the Standard Model later on (see the discussion in section~\ref{sec:after}). This second choice lowers $N_*$ by
a further 1.6--1.9 e-folds and makes $n_s$ redder by 0.0009--0.0014; the corresponding values of $n_s$ are given in
parentheses in table~\ref{tab:obs} and by the segments in figure~\ref{fig:nsr}.

\begin{table}[!htb]
\centering\footnotesize
\caption{Predictions for representative examples. $N_*$, $n_s$ and $r$ are computed with the CMB
condition~\eqref{eq:Ncmbwi} and $g=106.75$; the values in parentheses are $n_s$ for $g=45N_c^2/4$. All warm examples
satisfy every condition of section~\ref{sec:conditions}, and $\phi_c=\Mp$ for $p\ne2$. Data: inside
the 95\% range of Planck 2018 (Pl) or P-ACT-LB (ACT), or the 68\% (SPA1) or 95\% (SPA2) range of CMB-SPA. The cold
rows use the exact Mukhanov--Sasaki spectrum and eq.~\eqref{eq:Ncmb} with $g=106.75$.}\label{tab:obs}
\setlength{\tabcolsep}{2.6pt}
\begin{tabular}{lcccccccl}
\toprule
potential & $F$ [$\Mp$] & $\lambda$ [$\Mp^{-1}$] & $Q_*$ & $\Delta\phi$ [$\Mp$] & $N_*$ & $n_s$ ($n_s$ CFT) & $r$ & data\\
\midrule
$p=2$ (B1) & $6\times10^{-5}$ & $1.35\times10^4$ & 147 & 0.99 & 54.8 & 0.9657 (0.9645) & $1.1\times10^{-6}$ & Pl, SPA1\\
$p=2$ (B2) & $5\times10^{-5}$ & $2\times10^4$ & 189 & 0.87 & 54.7 & 0.9647 (0.9635) & $7.5\times10^{-7}$ & Pl, SPA2\\
$p=1$ (B3) & $4\times10^{-5}$ & $4\times10^4$ & 288 & 0.69 & 54.6 & 0.9689 (0.9676) & $5.5\times10^{-7}$ & Pl, ACT, SPA1\\
$p=2$ & $2\times10^{-4}$ & $10^3$ & 27 & 2.30 & 55.3 & 0.9703 (0.9694) & $1.1\times10^{-5}$ & Pl, ACT, SPA1\\
 & $4\times10^{-5}$ & $4\times10^4$ & 298 & 0.70 & 54.6 & 0.9626 (0.9613) & $5.3\times10^{-7}$ & Pl, SPA2\\
$p=1$ & $5\times10^{-5}$ & $2\times10^4$ & 180 & 0.86 & 54.6 & 0.9719 (0.9708) & $7.8\times10^{-7}$ & Pl, ACT, SPA2\\
$p=2/3$ & $5\times10^{-5}$ & $2\times10^4$ & 177 & 0.85 & 54.6 & 0.9740 (0.9729) & $7.8\times10^{-7}$ & ACT, SPA2\\
 & $4\times10^{-5}$ & $4\times10^4$ & 284 & 0.68 & 54.6 & 0.9708 (0.9695) & $5.5\times10^{-7}$ & Pl, ACT, SPA1\\
$p=3$ & $5\times10^{-5}$ & $2\times10^4$ & 199 & 0.89 & 54.7 & 0.9561 (0.9549) & $7.3\times10^{-7}$ & ---\\
 & $4\times10^{-5}$ & $4\times10^4$ & 309 & 0.71 & 54.6 & 0.9555 (0.9541) & $5.1\times10^{-7}$ & ---\\
\midrule
\multicolumn{9}{l}{CI with the same potentials, instant reheating:}\\
$p=2$ & \multicolumn{4}{l}{$V_*^{1/4}=2.0\times10^{16}$\,GeV} & 57.6 & 0.9651 & 0.138 & excluded by $r$\\
$p=3$ & \multicolumn{4}{l}{$V_*^{1/4}=2.2\times10^{16}$\,GeV} & 58.2 & 0.9564 & 0.205 & excluded by $r$\\
$p=1$ & \multicolumn{4}{l}{$V_*^{1/4}=1.7\times10^{16}$\,GeV} & 57.0 & 0.9731 & 0.071 & excluded by $r$\\
$p=2/3$ & \multicolumn{4}{l}{$V_*^{1/4}=1.6\times10^{16}$\,GeV} & 56.8 & 0.9749 & 0.053 & excluded by $r$\\
\bottomrule
\end{tabular}
\end{table}

We compare with the 95\% ranges of Planck 2018 \cite{Planck:2018jri}, $n_s\in[0.9565,0.9733]$, and of the combination of
ACT DR6 with Planck, CMB lensing and DESI BAO (P-ACT-LB) \cite{AtacamaCosmologyTelescope:2025blo,AtacamaCosmologyTelescope:2025nti},
$n_s\in[0.9675,0.9811]$, with the combination of SPT-3G, Planck and ACT (CMB-SPA) \cite{SPT-3G:2025bzu},
$n_s=0.9684\pm0.0030$, and with $r<0.036$ from BICEP/Keck (BK18) \cite{BICEP:2021xfz}. The results for representative
examples are collected in table~\ref{tab:obs} and figure~\ref{fig:nsr}.

For the quadratic potential the viable points with $\nu_*<0.5$ have $n_s\simeq0.960$--0.971 and $\alpha_s\simeq-6\times10^{-4}$, inside the Planck range. Those with $Q_*\lesssim90$ are also inside the P-ACT-LB range, and
those with $Q_*\lesssim170$, which include B1, inside the CMB-SPA 68\% range. The spectrum becomes redder as $\lambda F$ increases, because the
running of the kinetic term, the second term of eq.~\eqref{eq:nsvac}, becomes stronger. For $\nu_*>0.5$ and $Q_*\gtrsim10^3$ it falls below the Planck range. For the flattened potentials the first term is smaller in magnitude, and the spectrum is bluer: $n_s\simeq0.968$--0.977 for $p=1$ and
0.969--0.979 for $p=2/3$, again for $\nu_*<0.5$. At the largest $Q_*$, where the field at the pivot is below $\phi_c$, the local slope of the flattened potentials approaches the quadratic one, $p_{\rm eff}\simeq1.7$--1.8, and the predictions
of the three potentials are close to each other. B3 is an example with $p=1$ that agrees with the Planck and P-ACT-LB 95\% ranges and with the CMB-SPA 68\% range.

A potential that steepens above the Planck scale gives a redder spectrum. For $p=3$ with $\phi_c=\Mp$ we find $n_s\simeq0.954$--0.959, close to the lower edge of the Planck range and outside the ranges of
P-ACT-LB and CMB-SPA. Since the dissipation coefficient does not depend on the temperature, there is no growing mode that could make the spectrum of steep potentials
bluer at large $Q_*$, as happens in standard WI~\cite{Benetti:2016jhf}. The data thus favour potentials that are quadratic or flatter at the field values that correspond to the CMB scales.

Our results also show that the tensor-to-scalar ratio $r$ is tiny, $r\simeq10^{-8}$--$10^{-5}$ for the viable points with $p\le2$ and up to $8\times10^{-5}$ for $p=3$. 
The bath affects the tensor modes through its viscosity, which changes $P_T$ by only about 1\%.\footnote{The shear viscosity $\eta$ of the bath damps the tensor
modes at the rate $2\eta/\Mp^2$, and its thermal fluctuations source them. We have estimated both effects with $\eta=s/4\pi$, where $s$ is the entropy density, the value
of strongly coupled CFTs with a gravity dual, conjectured to be a lower bound for a wide class of systems~\cite{Kovtun:2004de}. For white noise, $\delta P_T/P_T\simeq4\rho_r/(3V_*)=0.6$--1.3\% for
our viable points, and the damping rate, at most $3\times10^{-3}H$, is too small to thermalize the tensor modes.} Since $A_s$ is fixed by the observations, $r$ then determines the inflation scale as in CI,
\begin{equation}
 r=\frac{2H_*^2}{\pi^2\Mp^2A_s}\simeq\frac{2V_*}{3\pi^2A_s\Mp^4},\qquad
 V_*^{1/4}\simeq1.0\times10^{16}\,{\rm GeV}\Big(\frac{r}{0.01}\Big)^{1/4},\label{eq:rV}
\end{equation}
where $3H_*^2\Mp^2\simeq V_*$ was used. This relation holds for any $Q_*$: the dissipation changes the value of $V_*$ required to reproduce $A_s$, and hence $r$, but not the relation between
them. In CI, $A_s=H_*^2/(8\pi^2\epsilon_H\Mp^2)$ ties the scale to
$\epsilon_H=r/16$. Here the same amplitude is reached at a much lower $H_*$, for two reasons: the friction slows the roll
by a factor $1+Q_*$, and the dissipative noise, with $T_{\rm eff}/H\simeq40$--200 and $Q_p\gg1$, enhances the curvature
power. The ratio $16\epsilon_H/r$, equal to one in CI, is $2\times10^5$ for B1 and $3\times10^5$ for B3. The
viable region has $V_*^{1/4}\simeq3\times10^{14}$--$3\times10^{15}$\,GeV, and its upper end is set by the cold boundary, where
$T_*/H_*\simeq2$. Since the band closes at large $F$, values $r\gtrsim10^{-4}$ are out of reach, well
below the sensitivity targeted by next-generation $B$-mode experiments, $\delta r<10^{-3}$ \cite{LiteBIRD:2022cnt}. For
comparison, CI with the same potentials gives $r=0.05$--0.27 and is excluded by the BK18 bound (table~\ref{tab:obs}).

\subsection{Post-inflationary evolution and issues left for further study}\label{sec:after}

We have not modelled the evolution of the bath after inflation, but the construction requires one. Here we summarize
its main requirements and the routes proposed in the literature, and then the issues left for further study. Strong dissipation at
temperatures below the cutoff needs $N_c\gg1$ \cite{Sundrum:2026jsb}; with RS2 gravity, $N_c\simeq2\times10^4$--$2\times10^6$
and $g_{\rm eff}=45N_c^2/4\simeq5\times10^9$--$5\times10^{13}$ in the viable band. A brane-localized Einstein--Hilbert term
\cite{Dvali:2000hr} would make $N_c$ a free parameter, but eq.~\eqref{eq:gammab}, maximized over $q\le0.802$ (condition (C3)) with $T/k$ at
the limit of condition (C4), still requires $N_c\gtrsim80$ for $Q\sim10$ and $N_c\gtrsim300$ for $Q\sim150$. A portal that only brings the CFT into
equilibrium with the Standard Model does not help, since energy is then shared in proportion to the number of degrees
of freedom and the CFT would remain as dark radiation. After inflation the hidden sector must leave the conformal phase
and develop a mass gap, and its lightest states must decay into the Standard Model before nucleosynthesis.

The natural agent for leaving the conformal phase is the deformation already present, $S_\Ocal$, which is relevant and
breaks conformal invariance explicitly; supergravity duals of $\mathcal N=4$ super-Yang--Mills theory deformed by masses
of this type flow to confining theories \cite{Girardello:1999bd,Polchinski:2000uf}. The difficulty is the one known from
Randall--Sundrum cosmology: at large $N$ the deconfinement transition is first order and its nucleation rate is
suppressed as $e^{-N^2}$, so that the universe can remain trapped in a supercooled conformal phase
\cite{Creminelli:2001th,Kaplan:2006yi}. Ways to complete the transition, with modified stabilizing potentials or an
external trigger, have been proposed \cite{Baratella:2018pxi,Agashe:2019lhy}, but they rely on moderate values of $N$.
When conformality is broken explicitly, as here, the deconfined black-brane branch can instead end at a minimal
temperature, below which the plasma becomes unstable \cite{Gursoy:2008bu}, and the conversion then proceeds without
tunnelling. Such a minimal temperature was also found in Randall--Sundrum-like geometries with a strong back-reaction of the stabilizing
scalar, where it limits the supercooling \cite{Mishra:2024ehr}. Whether the GHPT black branes with $S_\Ocal$ back-reacted have such a branch, and at what temperature
compared with the end of inflation, is a well-defined holographic calculation, beyond the scope of this work. A portal to the Standard Model must not
involve the $R$-symmetry, since gauging it with hypercharge would make the charge density of the bath electrically
charged. The best motivated option is the Higgs--glueball operator $|\mathcal H|^2\,{\rm Tr}F^2/M^2$ of hidden-valley models
\cite{Strassler:2006im,Juknevich:2009ji}, where $\mathcal H$ is the Higgs doublet, ${\rm Tr}F^2$ the hidden gauge kinetic operator
and $M$ the mass of the heavy states that generate it, either vector-like messengers or states on the UV brane, with
$M\sim F$. With a parametric width $\Gamma\sim m_0^5/(8\pi M^4)$ for glueballs of mass $m_0$, the lightest glueballs decay
before nucleosynthesis for $M\lesssim2\times10^{16}\,{\rm GeV}\,(m_0/10^9\,{\rm GeV})^{5/4}$. If the hidden entropy
reaches the Standard Model adiabatically, the consistent choice in eq.~\eqref{eq:Ncmbwi} is $g=45N_c^2/4$, which makes $n_s$
about $10^{-3}$ redder. An early era dominated by glueballs would lower $N_*$ further. Such an era can follow even a strongly
dissipative WI, as shown in ref.~\cite{Fujita:2025zoa} for an axion inflaton coupled to non-Abelian gauge fields, with glueballs that decay through a
similar dimension-six operator.

Some aspects of the evolution during inflation also deserve further study. The five-dimensional
embedding of the Kaloper--Sorbo coupling, compatible with the bulk gauge symmetry, has to be constructed. The $O(\alpha)$
corrections to the steady state, including the departure from equilibrium due to the drive and the deviations of the
noise kernel from the thermal form, should be computed. The viable points have $T_*/H_*\simeq2$, close to the limit of condition (C5), and the estimate of section~\ref{sec:thermal}, item (iii), suggests
that near the pivot these corrections may be larger than the assumed 10\%. The viable region would then move to larger $T_*/H_*$ or shrink.

The boundaries of the viable region also depend on the 10\% criterion. For the scans of figure~\ref{fig:scan}, with $k=F$ and the RS2 value of $N_c$, eq.~\eqref{eq:RS2}, the viable
points have $H/\gamma_{\rm QNM}\gtrsim0.08$ close to the pivot, and none of them would satisfy a 5\% criterion. This limit comes from the value of $N_c$ and not from the
dissipation mechanism. With the brane-localized Einstein--Hilbert term mentioned above, $N_c$ is smaller and the same energy density corresponds to a higher
temperature, while $\Up\simeq\pi\lambda\dot\phi$ does not depend on $N_c$. If $N_c$ is lowered by a factor of 5 in our equations, with all the rest unchanged, B2 and B3 satisfy the conditions of
section~\ref{sec:conditions} at the 5\% level, with $T_*/H_*\simeq4.7$ and 4.4, respectively, and with the same $Q_*$, $n_s$ and $r$ as in table~\ref{tab:bench}. The fraction $\varepsilon_{\rm ne}$ of eq.~\eqref{eq:epsne} at the
pivot then decreases from 0.37--0.39 to 0.18--0.19. The brane term must in this case provide 96\% of $\Mp^2$, and $N_c$ cannot be much smaller, since the charge parameter $q$ grows as $N_c$ decreases
and the bath then reaches the hairy phase near the end of inflation or soon after it. A complete study of this case requires the five-dimensional construction with the brane term.

Operators localized on the UV brane, discussed in
appendix~\ref{app:holo}, are the main uncertainty for the points with $\nu_*\gtrsim0.5$. 
Finally, the non-Gaussianity of the model, which SX expect to be distinguishable from that of CI
\cite{Sundrum:2026jsb}, is left for future work.

\section{Discussion and conclusions}\label{sec:conclusions}

We have constructed an explicit model of holographic WI, following the proposal of Sundrum and Xu
\cite{Sundrum:2026jsb}, and studied its background and perturbation dynamics. The model has no free bottom-up input
in the holographic sector: the bath is the charged black brane of the GHPT consistent truncation of type IIB supergravity.
The four-dimensional gravity is induced as in RS2 and the
inflaton is the $R$-axion with a Kaloper--Sorbo monodromy potential. 
The construction adds to the recent efforts to realize WI within string
theory~\cite{Chakraborty:2025yms,Berera:2025jbj,Chakraborty:2026eep}. Here, the string embedding fixes not only the
inflaton sector but also the bath and, through its response, the form of the dissipation coefficient.

The main result is the dissipation coefficient proportional to the inflaton velocity, $\Up\propto\dot\phi$,  and which depends
neither on the temperature nor on the charge of the bath. The reason is simple: the rolling inflaton drives the bath at a frequency $\mu_0=\dot\phi/F$ much larger than the temperature, where a CFT absorbs as in the vacuum.
Here $F$ is the energy scale of the derivative coupling of the inflaton to the charge current of the bath, $\partial_\mu\phi J^\mu/F$.
As a consequence, the perturbations feel a friction up to twice as large as the background one, the growing mode of standard WI is absent, and the noise is that of a bath with
an effective temperature well above $T$. The same response modifies the kinetic term of the inflaton by a function that varies logarithmically with $\mu_0$. This correction has little effect on the background, but it makes the
spectrum redder and must be included when the soft symmetry-breaking scale $|S_\Ocal|$ is comparable to $F$.

Imposing every consistency condition from horizon crossing to the end of inflation, we find viable WI in the strong
dissipative regime, from $Q_*\simeq18$ to several hundreds, with $T_*/H_*\simeq2$. The field excursion is sub-Planckian for $Q_*\gtrsim140$, as in our three benchmarks. The viable region is bounded by the relaxation time of the bath
and by the requirement that the drive frequency lies below the cutoff of the CFT; the superconducting instability of the charged bath is reached only at larger values of $F$ and $\lambda=|S_\Ocal|^2/F^3$. For the
quadratic potential we find $n_s\simeq0.960$--0.971, inside the Planck range, and the flattened potentials give bluer spectra, which also agree with the P-ACT-LB range. The running is $\alpha_s\simeq-6\times10^{-4}$, and the tensor-to-scalar ratio is
$r\simeq10^{-8}$--$10^{-5}$, which corresponds to an inflation scale of $3\times10^{14}$--$2\times10^{15}$\,GeV. Hence, the model
predicts that no primordial tensor modes will be detected by forthcoming experiments.

Two issues, discussed in section~\ref{sec:after}, are left for further study: the exit of the large-$N_c$ hidden sector from its conformal phase after inflation, with the transfer of its energy to the Standard Model
before nucleosynthesis, and the $O(\alpha)$ corrections to the holographic steady
state, which are largest near the pivot, where the viable points lie close to the assumed limit.

\acknowledgments

The author acknowledges partial support from Conselho
Nacional de Desenvolvimento Cient\'{\i}fico e Tecnol\'ogico (CNPq),
Grant No.~319307/2025-5, and from Funda\c{c}\~ao Carlos Chagas Filho
de Amparo \`a Pesquisa do Estado do Rio de Janeiro (FAPERJ), Grant
No. E-26/200.415/2026. R.O.R. also thanks Anthropic for a ``Claude Team plan for scientists'' discount.

\paragraph{Use of AI helping tools.} In preparing this manuscript, the author used
Claude (Opus 5.6 model, Anthropic) to assist with text clarity, formatting, searching the literature, developing ideas for the model 
construction and to derive and check intermediate equations, all under the author's supervision.
The numerical work was
performed with the code \texttt{holowi}, developed with Claude's assistance and described in appendix~\ref{app:numerics} 
and validated against
WI2easy~\cite{Rodrigues:2025neh}. The author has thoroughly reviewed and verified all text and numerical results and
takes complete responsibility for the final version.

\paragraph{Code and data availability.} The code used in this work, \texttt{holowi}, which solves the holographic input,
the background and the perturbations, and the data needed to reproduce every figure and table of this paper are
publicly available on Zenodo~\cite{Ramos:holowi} (also available in the github: https://github.com/RudneiRamos/holowi ).

\appendix
\section{Holographic response of the bath}\label{app:holo}

In this appendix we compute the spectral density of $\Ocal$,
the charged primary operator of dimension $\Delta_\Ocal$
dual to the bulk scalar, at finite temperature and charge, for a UV brane close to the boundary, and then the complete response of the vacuum for a
brane at the finite position $1/k$.

\subsection{Spectral density at finite temperature and charge}\label{app:spectral}

We work in the charged brane of minimal gauged supergravity. We use the radial
coordinate $z$ of the black brane, with the boundary at $z=0$ and the horizon at $z_h$, and set $u=z/z_h$ and $z_h=1$.
With the perturbation of the GHPT scalar written as $\psi=e^{-i\omega t+i\mathbf k\cdot\mathbf x}\varphi(u)$, the
linearized equation is
\begin{equation}
 u^5\Big(\frac{f\varphi'}{u^3}\Big)'+\frac{u^2}{f}\,\varpi(u)^2\varphi-u^2\mathbf k^2\varphi+3\varphi=0,\qquad
 \varpi(u)=\omega+2A_t(u),\label{eq:scalarODE}
\end{equation}
with the blackening factor $f=1-(1+2q^2)u^4+2q^2u^6$, $A_t=\mu_{\rm GHPT}(1-u^2)$, $\mu_{\rm GHPT}=3q/\sqrt2$ and
$T=(1-q^2)/\pi$, where a prime denotes the derivative with respect to $u$, $\mathbf k$ is the spatial momentum and $A_t$ the time component of the GHPT gauge field, in the gauge $A_t(1)=0$, so that $\omega$ is the frequency measured from the chemical potential of the
bath, i.e.\ the detuning $\dmu$. We start at $u=1-0.005$ from the ingoing Frobenius series
$\varphi=(1-u)^{-i\omega/4\pi T}\sum_{n\le12}c_n(1-u)^n$ \cite{Son:2002sd}, whose coefficients $c_n$ follow from eq.~\eqref{eq:scalarODE}, integrate to $u\simeq10^{-3}$ with an
eighth-order Runge--Kutta method at relative tolerance $10^{-12}$, and read the source and response coefficients, $\mathsf s$ and $\mathsf v$, from the
near-boundary expansion $\varphi=\mathsf s\,u+\mathsf v\,u^3+\mathsf l\,u^3\ln u$, with
$\mathsf l=-(\varpi(0)^2-\mathbf k^2)\mathsf s/2$; the logarithm is the one of holographic renormalization for
$\Delta=3$~\cite{deHaro:2000vlm}. The radial flux $(f/u^3)\,{\rm Im}(\varphi^*\varphi')=2\,{\rm Im}(\mathsf s^*\mathsf v)$ is
conserved and equals $\omega$ at the horizon, so that the spectral density in the SX normalization is
\begin{equation}
 \Acal_\Ocal(\omega)=4\,{\rm Im}\frac{\mathsf v}{\mathsf s}=\frac{2\omega}{|\mathsf s|^2},\qquad a_3=\frac{\Acal_\Ocal}{T^2}.
 \label{eq:Aholo}
\end{equation}
The spectral density, therefore, has the sign of $\omega$ for any $q$. Here $a_3$ is the dimensionless function of eq.~\eqref{eq:D}, i.e.\ $a_\Delta$ for $\Delta_\Ocal=3$. Below we write it as $a_3(x,q)$, with $x\equiv\omega/T=\dmu/T$, since $\mu/T$ is a
function of $q$ only, eq.~\eqref{eq:mu}.
Evaluated at the horizon, the same flux reproduces the SX expression of $\Gamma_\Ocal$ in eq.~\eqref{eq:GammaO}
identically: the two are the two ends of one conserved flux. The quasinormal modes are the complex frequencies at which
the ingoing solution has $\mathsf s=0$~\cite{Kovtun:2005ev,Berti:2009kk}, which we find with the same integration.

The computation passes the following checks. The background solves the Einstein--Maxwell equations of the GHPT action
exactly. At $\mu=0$ the static solution is $\varphi=u\,{}_2F_1(\frac14,\frac14;1;1-u^4)$, which gives
$a_3\to2\Gamma(3/4)^4\,x$ at low frequency, with ${}_2F_1$ the hypergeometric function and $\Gamma(3/4)$ the Euler gamma function; the numerical result agrees to $5\times10^{-8}$. At high frequency and $\mu=0$ the
vacuum limit $a_3\to\pi x^2$ is reached to $10^{-10}$ for $x\ge40$. At finite $\mu$ the vacuum limit is
set by the frequency at the boundary, $\varpi(0)$ in eq.~\eqref{eq:scalarODE}, which in units of $T$ is $x+\mu/T$:
$a_3\to\pi(x+\mu/T)^2$. The hairy-phase onset is found at
$q_c=0.81805$, i.e.\ $T_c/\mu_{\rm GHPT}=0.06068$, in agreement with ref.~\cite{Gubser:2009qm}. The flux is conserved to
$3\times10^{-11}$, and changes in the integration range, Frobenius order and tolerance move $a_3$ by at most
$3\times10^{-10}$. The function $a_3(x,q)$ is tabulated on $0\le q\le0.81$ and $10^{-3}\le x\le500$; beyond the table the
vacuum and low-frequency forms are used.

\begin{table}[!htb]
\centering\small
\caption{Holographic input along the steady state, $\dmu/T=\pi\sqrt2/q$, for $(\Delta_\Ocal,r_J)=(3,\sqrt6)$. Here $x=\dmu/T$ is the detuning in units of the temperature. The third
column measures the departure from the vacuum form~\eqref{eq:Upsvac}, and the last column is the smallest $T/H$ allowed
by conditions (C1), (C2) and (C5). The factor $f_{\rm b}$ of eq.~\eqref{eq:fb} is not included.}\label{tab:stage1}
\begin{tabular}{cccccccc}
\toprule
$q$ & $\dmu/T$ & $a_3/\pi(x+\mu/T)^2$ & $d\ln a_3/d\ln x$ & $\Up_p/\Up$ & $T_{\rm eff}/T$ & $\gamma_{\rm QNM}/T$ & min $T/H$\\
\midrule
0.1 & 44.43 & 1.000 & 1.941 & 2.00 & 11.44 & 4.578 & 2.18 \\
0.2 & 22.21 & 1.000 & 1.777 & 2.00 & 6.25 & 3.794 & 2.64 \\
0.3 & 14.81 & 0.998 & 1.558 & 2.02 & 4.75 & 3.125 & 3.20 \\
0.4 & 11.11 & 0.996 & 1.237 & 1.94 & 4.49 & 2.530 & 3.95 \\
0.5 & 8.89 & 1.008 & 0.849 & 1.70 & 5.24 & 1.977 & 5.06 \\
0.6 & 7.40 & 1.023 & 0.508 & 1.37 & 7.30 & 1.429 & 7.00 \\
0.7 & 6.35 & 1.009 & 0.323 & 1.25 & 9.87 & 0.844 & 11.85 \\
0.8 & 5.55 & 0.929 & 0.415 & 2.63 & 6.74 & 0.147 & 67.83 \\
\bottomrule
\end{tabular}
\end{table}

\begin{figure}[!htb]
\centering
\begin{subfigure}[t]{0.32\textwidth}\centering
 \includegraphics[width=\textwidth]{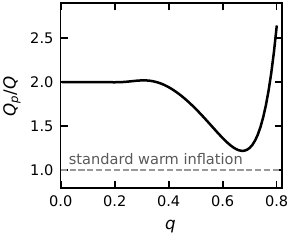}\caption{}\label{fig:stage1a}
\end{subfigure}\hfill
\begin{subfigure}[t]{0.32\textwidth}\centering
 \includegraphics[width=\textwidth]{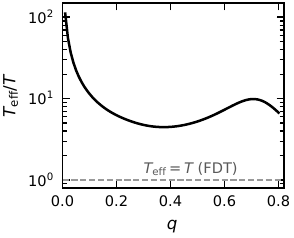}\caption{}\label{fig:stage1b}
\end{subfigure}\hfill
\begin{subfigure}[t]{0.32\textwidth}\centering
 \includegraphics[width=\textwidth]{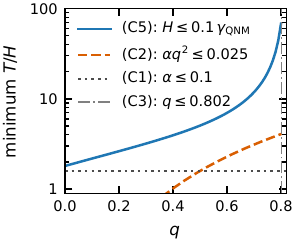}\caption{}\label{fig:stage1c}
\end{subfigure}
\caption{Holographic input along the steady state, as functions of the charge parameter $q$. (a) Ratio
$Q_p/Q=\Up_p/\Up$ of the friction on the perturbations to the background friction. (b) Effective noise temperature
$T_{\rm eff}/T$, eq.~\eqref{eq:Teff}. (c) Smallest $T/H$ allowed by conditions (C1), (C2) and (C5); condition (C3)
excludes $q>0.802$. The factor $f_{\rm b}$ of eq.~\eqref{eq:fb} is not included.}\label{fig:stage1}
\end{figure}

Table~\ref{tab:stage1} and figure~\ref{fig:stage1} summarize the results for the spectral density~\eqref{eq:Aholo} and
the quasinormal modes along the steady state. Along the whole steady state the spectral density keeps its vacuum form in
the boundary frequency, $a_3=\pi(x+\mu/T)^2$: the ratio differs from one by less than 1\% for $q\le0.5$ and by 2.4\% for
$q\le0.7$, and falls to 0.93 only at $q=0.8$, close to the onset of the hairy phase (third column of
table~\ref{tab:stage1}). The friction on the perturbations exceeds the background friction by
$\Up_p/\Up=(d\ln a_3/d\ln x)/\Sigma$, equal to 2 at small $q$ and between 1.2 and 2.6 up to $q=0.8$ (figure~\ref{fig:stage1a}), and the slope $d\ln a_3/d\ln x$ stays positive,
so there is no negative friction. The effective noise temperature is $T_{\rm eff}\ge4.5\,T$, with a minimum at
$q\simeq0.37$ (figure~\ref{fig:stage1b}). The smallest $T/H$ allowed by conditions (C1), (C2) and (C5) of
section~\ref{sec:conditions} is given in the last column of table~\ref{tab:stage1} and, as a function of $q$, in
figure~\ref{fig:stage1c}: condition (C5) is the strongest of the three for every $q$, and condition (C3) excludes
$q>0.802$. The slowest quasinormal mode decays at $\gamma_{\rm QNM}/T=5.53$ at $q=0$, with
$\omega/\pi T=\pm2.199-1.760\,i$, and becomes the soft mode of the instability at $q_c$, with $\gamma_{\rm QNM}/T=0.15$ at
$q=0.8$. Finite momentum changes $a_3$ at the steady state by at most 1.1\% for $|\mathbf k|\le2T$, so the relaxation rate
of the inflaton fluctuations at $|\mathbf k|\ll T$ is $\Gamma_\phi\simeq\Up_p$.

\subsection{Kinetic function and finite position of the brane}\label{app:real}

For $\mu_0\gg T$ the response of the CFT is that of the vacuum, and it can be obtained analytically for any position of the brane. In pure AdS, with radial coordinate $z$ and the brane at $z=1/k$, the
bulk scalar dual to $\Ocal$, driven at the frequency $\mu_0$ and with outgoing waves in the interior, is $\varphi\propto z^2H^{(1)}_1(\mu_0z)$. The boundary condition~\eqref{eq:bcUV} fixes the
value of the scalar at the brane to $S_\Ocal$, and the response is given by its derivative there, with $\varphi'=d\varphi/dz$,
\begin{equation}
 \frac{z\varphi'}{\varphi}\Big|_{z=1/k}=1+\nu\,\frac{H^{(1)}_0(\nu)}{H^{(1)}_1(\nu)},\qquad\nu=\frac{\mu_0}k.
 \label{eq:bulkvac}
\end{equation}
The first term is a constant that does not depend on $\dot\phi$. The second one, multiplied by $k^2|S_\Ocal|^2$, is the complete response. Its real part is a contribution to the effective Lagrangian density of the
inflaton and its imaginary part gives the rate of absorption,
\begin{equation}
 \Delta\mathcal L=k\mu_0|S_\Ocal|^2\,{\rm Re}\,\frac{H^{(1)}_0(\nu)}{H^{(1)}_1(\nu)},\qquad
 D=2k\mu_0|S_\Ocal|^2\,{\rm Im}\,\frac{H^{(1)}_0(\nu)}{H^{(1)}_1(\nu)}.
 \label{eq:response}
\end{equation}
With $\mu_0=\dot\phi/F$ and eq.~\eqref{eq:Ups}, the second expression is the dissipation coefficient of eq.~\eqref{eq:fb}. For $\nu\to0$ it reduces to $D=\pi|S_\Ocal|^2\mu_0^2$, i.e.\ to
$\Acal_\Ocal=\pi\mu_0^2$ and to eq.~\eqref{eq:Upsvac}. The vacuum is Lorentz invariant, so for a slowly varying inflaton $\mu_0^2$ is replaced by $X/F^2$ in the first
expression, which gives the kinetic function of eq.~\eqref{eq:PX}. Since the value of the scalar at the brane is fixed, there is no free constant in $\Delta\mathcal L$. For $\nu\ll1$, eq.~\eqref{eq:Z} gives
\begin{equation}
 Z_s\simeq1+\lambda F\Big(\ln\frac{k^2}{\mu_0^2}-0.77\Big).
 \label{eq:Zslog}
\end{equation}

We have checked these expressions by solving the bulk equation~\eqref{eq:scalarODE} on the charged brane with the UV brane at $z=1/k$. For $q\le0.1$, which covers the viable points at the pivot, the numerical
solution agrees with them to $2\times10^{-3}$ up to $\nu=1$. For larger $q$ and $\nu\le0.2$, as found towards the end of inflation, the difference in $Z_s-1$ is below 0.5\% for $q\le0.2$ and below 3\% for $q=0.3$.

The whole dependence on $\nu$ of a brane with the boundary condition~\eqref{eq:bcUV} is included in eqs.~\eqref{eq:fb} and \eqref{eq:PX}. What is not included are additional operators localized on the brane.
They would add to $h$ a term $c_1\nu^2$ and multiply the friction by $1+c_2\nu^2$, with unknown coefficients $c_1$ and $c_2$. To estimate their effect we have recomputed the benchmarks with
$c_1=\pm1$ or $c_2=\pm1$, at fixed $F$ and $\lambda$: $n_s$ changes by at most 0.005 for B1 and B3 and by 0.008 for B2, $\Delta\phi$ by at most 4\% and $r$ by at most 30\%. For
$\nu_*\gtrsim0.5$, coefficients of order one can change the solution completely.

\section{Perturbation equations}\label{app:pert}

We use the variables and gauge of WI2easy \cite{Rodrigues:2025neh}: the spatially flat gauge, the inflaton fluctuation
$\delta\phi$, the radiation energy density perturbation $\delta\rho_r$ and momentum potential $\Psi_r$, the lapse
perturbation $\varphi_L$ from the momentum constraint and the perturbed expansion $\kappa$ from the energy constraint,
and we add the charge perturbation $\delta n$. We set $\Mp=1$ and use cosmic time and physical wavenumber $k/a$.

\subsection{Perturbed dissipation}

The bath sees the injected chemical potential in its own frame, $\mu_0=u^\mu\partial_\mu\phi/F$,
with $u^\mu$ the four-velocity of the bath. Its perturbation is $\delta\mu_0=\delta v/F$, where
\begin{equation}
 \delta v\equiv\delta\dot\phi-\varphi_L\dot\phi
 \label{eq:udef}
\end{equation}
is the perturbation of the proper-time derivative of the inflaton. We write the charge-violation rate as a function of $\mu_0$, $T$ and $\mu$,
$D=|S_\Ocal|^2T^2a_3(x,q)f_{\rm b}(\nu)$, with $\nu$ given in eq.~\eqref{eq:fb}, $x=(\mu_0-\mu)/T$ and $y=\mu/T=3\sqrt2\pi q/(1-q^2)$. Then,
\begin{equation}
 \delta\Big(\frac DF\Big)=\Up_p\,\delta v+B,\qquad
 \Up_p=\frac{1}{F^2}\frac{\partial D}{\partial\mu_0},\qquad
 B\equiv\frac1F\Big(\frac{\partial D}{\partial T}\,\delta T+\frac{\partial D}{\partial\mu}\,\delta\mu\Big),
 \label{eq:dD}
\end{equation}
where each derivative is taken at fixed values of the other two variables,
$\partial D/\partial T=|S_\Ocal|^2Tf_{\rm b}\,[2a_3-x\partial_xa_3-y\,\partial_qa_3/\partial_qy]$ and
$\partial D/\partial\mu=|S_\Ocal|^2Tf_{\rm b}\,[\partial_qa_3/\partial_qy-\partial_xa_3]$.
The bath perturbations $(\delta T,\delta\mu)$ follow from $(\delta\rho_r,\delta n)$ through the Jacobian of
eqs.~\eqref{eq:eos}--\eqref{eq:mu}. The pressure perturbation is $\delta p_r=\delta\rho_r/3$ exactly, since the bath is
conformal, whatever $\delta n$.

\subsection{Linear equations}

The linear perturbations obey
\begin{eqnarray}
&& \frac{d}{dt}(Z_t\,\delta v)+(3HZ_t+\Up_p)\,\delta v+\Big(Z_s\frac{k^2}{a^2}+V''\Big)\delta\phi=\varphi_L\frac{d}{dt}(Z_s\dot\phi)+Z_s\dot\phi\,\kappa
   -B+\xi_\phi,\label{eq:p1} \nonumber \\ \\
&& \delta\dot\rho_r+4H\delta\rho_r=\frac{k^2}{a^2}\Psi_r+\frac{4\rho_r}{3}(\kappa-3H\varphi_L)
   +\dot\phi(\Up+\Up_p)\,\delta v 
+\Up\dot\phi^2\varphi_L+\dot\phi B-\dot\phi\,\xi_\phi,\label{eq:p2} \nonumber \\ \\
&& \dot\Psi_r+3H\Psi_r=-\frac{\delta\rho_r}{3}-\Up\dot\phi\,\delta\phi-\frac{4\rho_r}{3}\varphi_L,\label{eq:p3}\\
&& \delta\dot n+3H\delta n=\frac{3n}{4\rho_r}\frac{k^2}{a^2}\Psi_r+n(\kappa-3H\varphi_L)+F\Up_p\,\delta v
+F\Up\dot\phi\,\varphi_L+FB-F\xi_\phi,\label{eq:p4}
\end{eqnarray}
where $Z_s$ and $Z_t$ are given in eq.~\eqref{eq:Z}, and the lapse perturbation and the perturbed expansion follow from the momentum and energy constraints,
\begin{equation}
 \varphi_L=\frac{Z_s\dot\phi\,\delta\phi-\Psi_r}{2H},\qquad
 \kappa=-\frac{Z_t\dot\phi\,\delta v+V'\delta\phi+\delta\rho_r}{2H}.
 \label{eq:constraints}
\end{equation}
The comoving curvature perturbation is
\begin{equation}
 \Rcal=\frac{H}{Z_s\dot\phi^2+4\rho_r/3}\,\big(Z_s\dot\phi\,\delta\phi-\Psi_r\big).
 \label{eq:Rdef}
\end{equation}
The source terms carry the lapse factor of a proper-time rate. Charge diffusion, a term
$\propto(k/a)^2\sigma_Q\,\delta(\mu/T)$ with $\sigma_Q$ the charge conductivity, is neglected, since it matters only for $k/a\gtrsim\sqrt{2\pi TH}$, deep inside the
horizon. For $Z_s=Z_t=1$, $\Up_p=\Up$, $B=\dot\phi\,\delta\Up$ and no charge, eqs.~\eqref{eq:p1}--\eqref{eq:p3} coincide term by term
with those of standard WI \cite{Rodrigues:2025neh}. We have also checked that the time derivative of the energy constraint in eq.~\eqref{eq:constraints}
reproduces the Raychaudhuri equation for arbitrary $Z_s$, $Z_t$, $\Up$, $\Up_p$ and $B$: the new terms cancel between the inflaton and
the bath, and total energy--momentum is conserved.

The coefficient of $\delta\ddot\phi$, $Z_t$, is positive for all the benchmarks. For $\lambda F\gtrsim2$ it can become negative, but this signals only the breakdown of the expansion in time derivatives at
frequencies of order $\mu_0$, much larger than those of the modes that determine the spectrum. We have verified that the full frequency-dependent response has no unstable modes for $\nu\le1$. The modes that
determine the spectrum are overdamped, $\Up_p\,\delta\dot\phi\simeq-Z_s(k^2/a^2)\,\delta\phi$, and do not depend on $Z_t$.

\subsection{Noise}

The stochastic part of $D$, $\xi_D$, enters eqs.~\eqref{eq:p1}, \eqref{eq:p2} and \eqref{eq:p4} as
$\xi_\phi=-\xi_D/F$, $-\dot\phi\,\xi_\phi=\mu_0\xi_D$ and $-F\xi_\phi=\xi_D$: a single source, fully correlated, which
conserves energy and charge. Its symmetrized correlator is $|S_\Ocal|^2\coth(\dmu/2T)\,\Acal_\Ocal(\dmu)f_{\rm b}(\nu)=D\coth(\dmu/2T)$
\cite{deBoer:2008gu,Son:2009vu}, so that
\begin{equation}
 \langle\xi_\phi(t,\mathbf x)\xi_\phi(t',\mathbf x')\rangle=\frac{2\Up_pT_{\rm eff}}{a^3}\,\delta(t-t')\,
 \delta^3(\mathbf x-\mathbf x'),\label{eq:noise}
\end{equation}
with $T_{\rm eff}$ given by eq.~\eqref{eq:Teff}. We use the correlator at zero wavenumber. Its dependence on $k/a$ at freeze-out, where $k/a\simeq0.1\mu_0$ for the benchmarks, lowers the
spectrum by less than 2\% and changes $n_s$ by $10^{-4}$. The noise is white on the scales of interest when its correlation time,
$1/\gamma_{\rm QNM}$, is short compared with $1/H$, which is condition (C5).

\subsection{Initial state and spectrum}

As in WI2easy~\cite{Rodrigues:2025neh}, the power spectrum is computed by
integrating the moment (covariance) equations for $(\delta\phi,\delta\dot\phi/H,\delta\rho_r,\Psi_r,\delta n)$ for each
comoving wavenumber $k$, starting deep inside the horizon, seven e-folds before horizon crossing, $k/aH=e^7$, until
$\Rcal$ freezes, i.e.\ until it changes by less than $10^{-5}$ per e-fold. When $\Gamma_\phi\simeq\Up_p\ge H$ the
inflaton fluctuations start with zero covariance and receive, besides the dissipative noise~\eqref{eq:noise}, the
quantum noise of standard WI with $Q\to Q_p/Z_t$ and an overall factor $1/Z_t$, and occupation number $n_{\rm BE}(H/T_{\rm eff})$; otherwise they
start in the Bunch--Davies state. $P_\Rcal$, $n_s$ and $\alpha_s$ follow from a quadratic fit of $\ln P_\Rcal$ to five
modes around the pivot. The quantum noise contributes 3\% of the spectrum for the benchmarks, which is therefore dominated by the dissipative noise.

\subsection{Absence of the growing mode}

For $\Up=\pi\lambda\dot\phi f_{\rm b}$ the rate $D=\pi|S_\Ocal|^2\mu_0^2f_{\rm b}(\nu)$ depends only on $\mu_0$, so that
the response term in eq.~\eqref{eq:dD} vanishes identically, $B=0$; it is nonzero only through the
small departures of $a_3$ from its vacuum form. To quantify its effect, we
recomputed the spectrum with $B$ switched off, at fixed $m$ and $N_*$. For B1, B2, B3 and the $p=2$ point of table~\ref{tab:obs} with $Q_*=27$, both $P_\Rcal$ and $n_s$ change by less than
$10^{-6}$. In standard WI, with the same code, the response term increases $P_\Rcal$ by a factor of 1.8 at $Q_*=1$ and of 15 at $Q_*=10$ for $\Up\propto T$, and of 21 and $4\times10^3$ for
$\Up\propto T^3$, in agreement with WI2easy.

\section{Numerical implementation and validation}\label{app:numerics}

The model differs from standard WI in the bath, which has two variables and a non-trivial equation of state, in the
dissipation, which is given by a tabulated finite-frequency response, and in the noise. We have therefore written a new
code, \texttt{holowi}. The spectral density of appendix~\ref{app:holo} is computed in Python and tabulated; the functions $f_{\rm b}$, $Z_s$ and $Z_t$ are evaluated analytically. The background
equations~\eqref{eq:bg1}--\eqref{eq:bg4} and the perturbations of appendix~\ref{app:pert} are solved by two independent
implementations: a Python reference code and a Fortran code, about 500 times faster, used for the scans. The Fortran
code interpolates $\ln a_3(q,\ln x)$ with bicubic Hermite patches built from the nodal values and derivatives of the
Python spline, which it reproduces to $10^{-10}$. The background is integrated in e-folds with an adaptive
Dormand--Prince scheme, starting from the slow-roll steady state~\eqref{eq:sr}; the initial field value is found by
bisection and $m$ is fixed by $P_\Rcal(k_*)=2.1\times10^{-9}$. The consistency conditions are evaluated on the full
background between the pivot and the end of inflation. A linearly implicit Rosenbrock scheme gives the same $P_\Rcal$ to
$3\times10^{-6}$ and $n_s$ to $10^{-8}$.

When $Z_t$ is much smaller than $Z_s$ the equations become stiff, although the overdamped solution does not depend on $Z_t$. In the numerical solutions we therefore use $Z_t\ge0.3Z_s$. Removing this
bound changes $n_s$ by at most about $5\times10^{-5}$ for the benchmarks.

\subsection{Validation}

With the charge switched off, $\Up=C_\Up T^c$, where $C_\Up$ and $c$ are constants, and $\rho_r=(\pi^2g_*/30)T^4$, where $g_*$ is the effective number of relativistic degrees of freedom, both codes were
compared with WI2easy \cite{Rodrigues:2025neh} for $V=\frac12m^2\phi^2$, $c=1$ and 3, $Q_*=0.01$--10, $g_*=100$ and a
thermal inflaton, at the same $m$ and $C_\Up$, with the noise $2\Up T$ of standard WI. The Fortran code reproduces WI2easy to $10^{-5}$ in $P_\Rcal$ and
$2\times10^{-6}$ in $n_s$, including $c=3$, $Q_*=10$, where the growing mode raises the spectrum by orders of magnitude.
For the benchmarks of the holographic model the two implementations agree to $10^{-4}$ in $P_\Rcal$ and $2\times10^{-6}$ in $n_s$. In the cold
limit the code gives $n_s=0.9664$ and $r=0.133$ for $m^2\phi^2$ at $N_*=60$. The full background reproduces the slow-roll
steady state at the pivot to $10^{-3}$ in $T/H$, $q$ and $Q$.

\subsection{CMB condition}

For eq.~\eqref{eq:Ncmbwi} the code continues the background past $\epsilon_H=1$ until the total
equation of state, $w=(P-V+\rho_r/3)/(Z_s\dot\phi^2-P+V+\rho_r)$, with $P$ given in eq.~\eqref{eq:PX}, reaches 0.33, checking that the bath
remains away from the hairy phase. At six standard WI points ($c=1$, 3; $Q_*=0.1$, 1, 10; $g_*=100$) the e-folds after
the end of inflation agree with WI2easy to 0.011, $N_*$ to 0.01, $n_s$ to $5\times10^{-6}$ and $r$ to 0.7\%.

\subsection{Cold inflation}

For the CI results of table~\ref{tab:obs} we solve the exact background and
the Mukhanov--Sasaki equation for each mode, starting in the Bunch--Davies vacuum. The mass $m$ is fixed by $A_s$, and
$N_*$ by eq.~\eqref{eq:Ncmb} with instant reheating, which gives CI its largest $N_*$ and bluest $n_s$.

\providecommand{\href}[2]{#2}\begingroup\raggedright\endgroup


\begin{thebibliography}{10}




\bibitem{Berera:1995ie}
A.~Berera,
\emph{Warm inflation},
Phys. Rev. Lett. \textbf{75} (1995), 3218-3221
doi:10.1103/PhysRevLett.75.3218
[arXiv:astro-ph/9509049 [astro-ph]].

\bibitem{Berera:1995wh}
A.~Berera and L.~Z.~Fang,
\emph{Thermally induced density perturbations in the inflation era},
Phys. Rev. Lett. \textbf{74} (1995), 1912-1915
doi:10.1103/PhysRevLett.74.1912
[arXiv:astro-ph/9501024 [astro-ph]].

\bibitem{Berera:2008ar}
A.~Berera, I.~G.~Moss and R.~O.~Ramos,
\emph{Warm Inflation and its Microphysical Basis},
Rept. Prog. Phys. \textbf{72} (2009), 026901
doi:10.1088/0034-4885/72/2/026901
[arXiv:0808.1855 [hep-ph]].

\bibitem{Kamali:2023lzq}
V.~Kamali, M.~Motaharfar and R.~O.~Ramos,
\emph{Recent Developments in Warm Inflation},
Universe \textbf{9} (2023) no.3, 124
doi:10.3390/universe9030124
[arXiv:2302.02827 [hep-ph]].

\bibitem{Berera:2023liv}
A.~Berera,
\emph{The Warm Inflation Story},
Universe \textbf{9} (2023) no.6, 272
doi:10.3390/universe9060272
[arXiv:2305.10879 [hep-ph]].

\bibitem{Motaharfar:2018zyb}
M.~Motaharfar, V.~Kamali and R.~O.~Ramos,
\emph{Warm inflation as a way out of the swampland},
Phys. Rev. D \textbf{99} (2019) no.6, 063513
doi:10.1103/PhysRevD.99.063513
[arXiv:1810.02816 [astro-ph.CO]].

\bibitem{Das:2018rpg}
S.~Das,
\emph{Warm Inflation in the light of Swampland Criteria},
Phys. Rev. D \textbf{99} (2019) no.6, 063514
doi:10.1103/PhysRevD.99.063514
[arXiv:1810.05038 [hep-th]].

\bibitem{Chakraborty:2025yms}
D.~Chakraborty and R.~O.~Ramos,
\emph{Warming up the fibres},
JHEP \textbf{09} (2025), 020
doi:10.1007/JHEP09(2025)020
[arXiv:2505.04447 [hep-th]].

\bibitem{Berera:2025jbj}
A.~Berera, H.~Bernardo, S.~Brahma, J.~Calder\'on-Figueroa, R.~O.~Ramos and M.~W.~Toomey,
\emph{Heterotic warm inflation},
JHEP \textbf{06} (2026), 099
doi:10.1007/JHEP06(2026)099
[arXiv:2509.15125 [hep-th]].

\bibitem{Chakraborty:2026eep}
D.~Chakraborty and R.~O.~Ramos,
\emph{Warm warped throats},
JHEP \textbf{09} (2026), 214
doi:10.1007/JHEP09(2026)214
[arXiv:2603.29781 [hep-th]].

\bibitem{Bastero-Gil:2014raa}
M.~Bastero-Gil, A.~Berera, I.~G.~Moss and R.~O.~Ramos,
\emph{Theory of non-Gaussianity in warm inflation},
JCAP \textbf{12} (2014), 008
doi:10.1088/1475-7516/2014/12/008
[arXiv:1408.4391 [astro-ph.CO]].

\bibitem{Mirbabayi:2022cbt}
M.~Mirbabayi and A.~Gruzinov,
\emph{Shapes of non-Gaussianity in warm inflation},
JCAP \textbf{02} (2023), 012
doi:10.1088/1475-7516/2023/02/012
[arXiv:2205.13227 [astro-ph.CO]].

\bibitem{Berera:1998gx}
A.~Berera, M.~Gleiser and R.~O.~Ramos,
\emph{Strong dissipative behavior in quantum field theory},
Phys. Rev. D \textbf{58} (1998), 123508
doi:10.1103/PhysRevD.58.123508
[arXiv:hep-ph/9803394 [hep-ph]].

\bibitem{Yokoyama:1998ju}
J.~Yokoyama and A.~D.~Linde,
\emph{Is warm inflation possible?},
Phys. Rev. D \textbf{60} (1999), 083509
doi:10.1103/PhysRevD.60.083509
[arXiv:hep-ph/9809409 [hep-ph]].

\bibitem{Berera:1998px}
A.~Berera, M.~Gleiser and R.~O.~Ramos,
\emph{A First principles warm inflation model that solves the cosmological horizon / flatness problems},
Phys. Rev. Lett. \textbf{83} (1999), 264-267
doi:10.1103/PhysRevLett.83.264
[arXiv:hep-ph/9809583 [hep-ph]].

\bibitem{Bastero-Gil:2010dgy}
M.~Bastero-Gil, A.~Berera and R.~O.~Ramos,
\emph{Dissipation coefficients from scalar and fermion quantum field interactions},
JCAP \textbf{09} (2011), 033
doi:10.1088/1475-7516/2011/09/033
[arXiv:1008.1929 [hep-ph]].

\bibitem{Bastero-Gil:2012akf}
M.~Bastero-Gil, A.~Berera, R.~O.~Ramos and J.~G.~Rosa,
\emph{General dissipation coefficient in low-temperature warm inflation},
JCAP \textbf{01} (2013), 016
doi:10.1088/1475-7516/2013/01/016
[arXiv:1207.0445 [hep-ph]].

\bibitem{Bastero-Gil:2016qru}
M.~Bastero-Gil, A.~Berera, R.~O.~Ramos and J.~G.~Rosa,
\emph{Warm Little Inflaton},
Phys. Rev. Lett. \textbf{117} (2016) no.15, 151301
doi:10.1103/PhysRevLett.117.151301
[arXiv:1604.08838 [hep-ph]].

\bibitem{Berghaus:2019whh}
K.~V.~Berghaus, P.~W.~Graham and D.~E.~Kaplan,
\emph{Minimal Warm Inflation},
JCAP \textbf{03} (2020), 034
[erratum: JCAP \textbf{10} (2023), E02]
doi:10.1088/1475-7516/2020/03/034
[arXiv:1910.07525 [hep-ph]].

\bibitem{Laine:2021ego}
M.~Laine and S.~Procacci,
\emph{Minimal warm inflation with complete medium response},
JCAP \textbf{06} (2021), 031
doi:10.1088/1475-7516/2021/06/031
[arXiv:2102.09913 [hep-ph]].

\bibitem{Broadberry:2025ggb}
E.~Broadberry, A.~Hook and S.~Mondal,
\emph{Warm inflation with pseudo-scalar couplings},
JHEP \textbf{08} (2026), 072
doi:10.1007/JHEP08(2026)072
[arXiv:2505.07943 [hep-ph]].

\bibitem{Berghaus:2025dqi}
K.~V.~Berghaus, M.~Drewes and S.~Zell,
\emph{Warm Inflation with the Standard Model},
Phys. Rev. Lett. \textbf{135} (2025) no.17, 171002
doi:10.1103/9nn9-bsm9
[arXiv:2503.18829 [hep-ph]].

\bibitem{ORamos:2025uqs}
R.~O.~Ramos and G.~S.~Rodrigues,
\emph{Viability of warm inflation with standard model interactions},
Phys. Rev. D \textbf{111} (2025) no.12, 123527
doi:10.1103/wn1m-19gt
[arXiv:2504.20943 [hep-ph]].

\bibitem{Bastero-Gil:2026ypn}
M.~Bastero-Gil, P.~Garc{\'\i}a Osorio and A.~Torres Manso,
\emph{Not so minimal warm inflation},
JCAP \textbf{08} (2026), 027
doi:10.1088/1475-7516/2026/08/027
[arXiv:2603.12856 [hep-ph]].

\bibitem{Ghoshal:2026qio}
A.~Ghoshal and A.~Strumia,
\emph{Challenges for minimal warm inflation in the Standard Model and beyond},
[arXiv:2611.09893 [hep-ph]].

\bibitem{Ghoshal:2026vtp}
A.~Ghoshal and A.~Strumia,
\emph{Ohmic warm inflation},
[arXiv:2611.27986 [hep-ph]].

\bibitem{Mojahed:2026brt}
M.~A.~Mojahed,
\emph{Thermodynamic constraints on warm inflation with the Standard Model},
[arXiv:2611.31600 [hep-ph]].

\bibitem{Mukaida:2026dxt}
K.~Mukaida, T.~Tsuji and H.~Watanabe,
\emph{Fate of the Electroweak Vacuum in Standard Model Warm Inflation},
[arXiv:2612.07872 [hep-ph]].

\bibitem{Graham:2009bf}
C.~Graham and I.~G.~Moss,
\emph{Density fluctuations from warm inflation},
JCAP \textbf{07} (2009), 013
doi:10.1088/1475-7516/2009/07/013
[arXiv:0905.3500 [astro-ph.CO]].

\bibitem{Bastero-Gil:2014jsa}
M.~Bastero-Gil, A.~Berera, I.~G.~Moss and R.~O.~Ramos,
\emph{Cosmological fluctuations of a random field and radiation fluid},
JCAP \textbf{05} (2014), 004
doi:10.1088/1475-7516/2014/05/004
[arXiv:1401.1149 [astro-ph.CO]].

\bibitem{Rodrigues:2025neh}
G.~S.~Rodrigues and R.~O.~Ramos,
\emph{WI2easy: warm inflation dynamics made easy},
JCAP \textbf{09} (2025), 014
doi:10.1088/1475-7516/2025/09/014
[arXiv:2504.17760 [astro-ph.CO]].

\bibitem{Sundrum:2026jsb}
R.~Sundrum and Z.~Xu,
\emph{Holographic Warm Inflation},
[arXiv:2612.08191 [hep-th]].

\bibitem{Maldacena:1997re}
J.~M.~Maldacena,
\emph{The Large $N$ limit of superconformal field theories and supergravity},
Adv. Theor. Math. Phys. \textbf{2} (1998), 231-252
doi:10.4310/ATMP.1998.v2.n2.a1
[arXiv:hep-th/9711200 [hep-th]].

\bibitem{Gubser:1998bc}
S.~S.~Gubser, I.~R.~Klebanov and A.~M.~Polyakov,
\emph{Gauge theory correlators from noncritical string theory},
Phys. Lett. B \textbf{428} (1998), 105-114
doi:10.1016/S0370-2693(98)00377-3
[arXiv:hep-th/9802109 [hep-th]].

\bibitem{Witten:1998qj}
E.~Witten,
\emph{Anti de Sitter space and holography},
Adv. Theor. Math. Phys. \textbf{2} (1998), 253-291
doi:10.4310/ATMP.1998.v2.n2.a2
[arXiv:hep-th/9802150 [hep-th]].

\bibitem{Mohammadi:2021gvf}
A.~Mohammadi,
\emph{Holographic warm inflation},
Phys. Rev. D \textbf{104} (2021) no.12, 123538
doi:10.1103/PhysRevD.104.123538
[arXiv:2109.00247 [gr-qc]].

\bibitem{Ghosh:2024jvs}
M.~Ghosh, P.~Rudra, S.~Chattopadhyay and B.~Pourhassan,
\emph{Warm inflation with Barrow holographic dark energy},
Nucl. Phys. B \textbf{1017} (2025), 116933
doi:10.1016/j.nuclphysb.2025.116933
[arXiv:2406.02639 [gr-qc]].

\bibitem{Bouabdallaoui:2022wyp}
Z.~Bouabdallaoui, A.~Errahmani, M.~Bouhmadi-L{\'o}pez and T.~Ouali,
\emph{Scalar warm inflation in holographic cosmology},
Phys. Rev. D \textbf{105} (2022) no.4, 043513
doi:10.1103/PhysRevD.105.043513
[arXiv:2203.05047 [hep-th]].

\bibitem{Gubser:2009qm}
S.~S.~Gubser, C.~P.~Herzog, S.~S.~Pufu and T.~Tesileanu,
\emph{Superconductors from Superstrings},
Phys. Rev. Lett. \textbf{103} (2009), 141601
doi:10.1103/PhysRevLett.103.141601
[arXiv:0907.3510 [hep-th]].

\bibitem{Randall:1999vf}
L.~Randall and R.~Sundrum,
\emph{An Alternative to compactification},
Phys. Rev. Lett. \textbf{83} (1999), 4690-4693
doi:10.1103/PhysRevLett.83.4690
[arXiv:hep-th/9906064 [hep-th]].

\bibitem{Gubser:1999vj}
S.~S.~Gubser,
\emph{AdS / CFT and gravity},
Phys. Rev. D \textbf{63} (2001), 084017
doi:10.1103/PhysRevD.63.084017
[arXiv:hep-th/9912001 [hep-th]].

\bibitem{Kaloper:2008fb}
N.~Kaloper and L.~Sorbo,
\emph{A Natural Framework for Chaotic Inflation},
Phys. Rev. Lett. \textbf{102} (2009), 121301
doi:10.1103/PhysRevLett.102.121301
[arXiv:0811.1989 [hep-th]].

\bibitem{Kaloper:2011jz}
N.~Kaloper, A.~Lawrence and L.~Sorbo,
\emph{An Ignoble Approach to Large Field Inflation},
JCAP \textbf{03} (2011), 023
doi:10.1088/1475-7516/2011/03/023
[arXiv:1101.0026 [hep-th]].

\bibitem{Planck:2018jri}
Y.~Akrami \textit{et al.} [Planck],
\emph{Planck 2018 results. X. Constraints on inflation},
Astron. Astrophys. \textbf{641} (2020), A10
doi:10.1051/0004-6361/201833887
[arXiv:1807.06211 [astro-ph.CO]].

\bibitem{AtacamaCosmologyTelescope:2025blo}
T.~Louis \textit{et al.} [Atacama Cosmology Telescope],
\emph{The Atacama Cosmology Telescope: DR6 power spectra, likelihoods and {\ensuremath{\Lambda}}CDM parameters},
JCAP \textbf{11} (2025), 062
doi:10.1088/1475-7516/2025/11/062
[arXiv:2503.14452 [astro-ph.CO]].

\bibitem{AtacamaCosmologyTelescope:2025nti}
E.~Calabrese \textit{et al.} [Atacama Cosmology Telescope],
\emph{The Atacama Cosmology Telescope: DR6 constraints on extended cosmological models},
JCAP \textbf{11} (2025), 063
doi:10.1088/1475-7516/2025/11/063
[arXiv:2503.14454 [astro-ph.CO]].

\bibitem{SPT-3G:2025bzu}
E.~Camphuis \textit{et al.} [SPT-3G],
\emph{SPT-3G D1: CMB temperature and polarization power spectra and cosmology from 2019 and 2020 observations of the SPT-3G main field},
Phys. Rev. D \textbf{113} (2026) no.8, 083504
doi:10.1103/7wt3-9v2y
[arXiv:2506.20707 [astro-ph.CO]].

\bibitem{BICEP:2021xfz}
P.~A.~R.~Ade \textit{et al.} [BICEP and Keck],
\emph{Improved Constraints on Primordial Gravitational Waves using Planck, WMAP, and BICEP/Keck Observations through the 2018 Observing Season},
Phys. Rev. Lett. \textbf{127} (2021) no.15, 151301
doi:10.1103/PhysRevLett.127.151301
[arXiv:2110.00483 [astro-ph.CO]].

\bibitem{Chamblin:1999tk}
A.~Chamblin, R.~Emparan, C.~V.~Johnson and R.~C.~Myers,
\emph{Charged AdS black holes and catastrophic holography},
Phys. Rev. D \textbf{60} (1999), 064018
doi:10.1103/PhysRevD.60.064018
[arXiv:hep-th/9902170 [hep-th]].

\bibitem{Kovtun:2005ev}
P.~K.~Kovtun and A.~O.~Starinets,
\emph{Quasinormal modes and holography},
Phys. Rev. D \textbf{72} (2005), 086009
doi:10.1103/PhysRevD.72.086009
[arXiv:hep-th/0506184 [hep-th]].

\bibitem{Berti:2009kk}
E.~Berti, V.~Cardoso and A.~O.~Starinets,
\emph{Quasinormal modes of black holes and black branes},
Class. Quant. Grav. \textbf{26} (2009), 163001
doi:10.1088/0264-9381/26/16/163001
[arXiv:0905.2975 [gr-qc]].

\bibitem{Chesler:2008hg}
P.~M.~Chesler and L.~G.~Yaffe,
\emph{Horizon formation and far-from-equilibrium isotropization in supersymmetric Yang-Mills plasma},
Phys. Rev. Lett. \textbf{102} (2009), 211601
doi:10.1103/PhysRevLett.102.211601
[arXiv:0812.2053 [hep-th]].

\bibitem{Balasubramanian:2010ce}
V.~Balasubramanian, A.~Bernamonti, J.~de Boer, N.~Copland, B.~Craps, E.~Keski-Vakkuri, B.~Muller, A.~Schafer, M.~Shigemori and W.~Staessens,
\emph{Thermalization of Strongly Coupled Field Theories},
Phys. Rev. Lett. \textbf{106} (2011), 191601
doi:10.1103/PhysRevLett.106.191601
[arXiv:1012.4753 [hep-th]].

\bibitem{Gubser:2008px}
S.~S.~Gubser,
\emph{Breaking an Abelian gauge symmetry near a black hole horizon},
Phys. Rev. D \textbf{78} (2008), 065034
doi:10.1103/PhysRevD.78.065034
[arXiv:0801.2977 [hep-th]].

\bibitem{Hartnoll:2008vx}
S.~A.~Hartnoll, C.~P.~Herzog and G.~T.~Horowitz,
\emph{Building a Holographic Superconductor},
Phys. Rev. Lett. \textbf{101} (2008), 031601
doi:10.1103/PhysRevLett.101.031601
[arXiv:0803.3295 [hep-th]].

\bibitem{Hartnoll:2008kx}
S.~A.~Hartnoll, C.~P.~Herzog and G.~T.~Horowitz,
\emph{Holographic Superconductors},
JHEP \textbf{12} (2008), 015
doi:10.1088/1126-6708/2008/12/015
[arXiv:0810.1563 [hep-th]].

\bibitem{Arkani-Hamed:2000ijo}
N.~Arkani-Hamed, M.~Porrati and L.~Randall,
\emph{Holography and phenomenology},
JHEP \textbf{08} (2001), 017
doi:10.1088/1126-6708/2001/08/017
[arXiv:hep-th/0012148 [hep-th]].

\bibitem{Freese:1990rb}
K.~Freese, J.~A.~Frieman and A.~V.~Olinto,
\emph{Natural inflation with pseudo - Nambu-Goldstone bosons},
Phys. Rev. Lett. \textbf{65} (1990), 3233-3236
doi:10.1103/PhysRevLett.65.3233

\bibitem{Silverstein:2008sg}
E.~Silverstein and A.~Westphal,
\emph{Monodromy in the CMB: Gravity Waves and String Inflation},
Phys. Rev. D \textbf{78} (2008), 106003
doi:10.1103/PhysRevD.78.106003
[arXiv:0803.3085 [hep-th]].

\bibitem{McAllister:2008hb}
L.~McAllister, E.~Silverstein and A.~Westphal,
\emph{Gravity Waves and Linear Inflation from Axion Monodromy},
Phys. Rev. D \textbf{82} (2010), 046003
doi:10.1103/PhysRevD.82.046003
[arXiv:0808.0706 [hep-th]].

\bibitem{Dong:2010in}
X.~Dong, B.~Horn, E.~Silverstein and A.~Westphal,
\emph{Simple exercises to flatten your potential},
Phys. Rev. D \textbf{84} (2011), 026011
doi:10.1103/PhysRevD.84.026011
[arXiv:1011.4521 [hep-th]].

\bibitem{McAllister:2014mpa}
L.~McAllister, E.~Silverstein, A.~Westphal and T.~Wrase,
\emph{The Powers of Monodromy},
JHEP \textbf{09} (2014), 123
doi:10.1007/JHEP09(2014)123
[arXiv:1405.3652 [hep-th]].

\bibitem{Son:2002sd}
D.~T.~Son and A.~O.~Starinets,
\emph{Minkowski space correlators in AdS / CFT correspondence: Recipe and applications},
JHEP \textbf{09} (2002), 042
doi:10.1088/1126-6708/2002/09/042
[arXiv:hep-th/0205051 [hep-th]].

\bibitem{Zhang:2009ge}
Y.~Zhang,
\emph{Warm Inflation With A General Form Of The Dissipative Coefficient},
JCAP \textbf{03} (2009), 023
doi:10.1088/1475-7516/2009/03/023
[arXiv:0903.0685 [hep-ph]].

\bibitem{Visinelli:2016rhn}
L.~Visinelli,
\emph{Observational Constraints on Monomial Warm Inflation},
JCAP \textbf{07} (2016), 054
doi:10.1088/1475-7516/2016/07/054
[arXiv:1605.06449 [astro-ph.CO]].

\bibitem{Das:2020lut}
S.~Das and R.~O.~Ramos,
\emph{Graceful exit problem in warm inflation},
Phys. Rev. D \textbf{103} (2021) no.12, 123520
doi:10.1103/PhysRevD.103.123520
[arXiv:2005.01122 [gr-qc]].

\bibitem{deBoer:2008gu}
J.~de Boer, V.~E.~Hubeny, M.~Rangamani and M.~Shigemori,
\emph{Brownian motion in AdS/CFT},
JHEP \textbf{07} (2009), 094
doi:10.1088/1126-6708/2009/07/094
[arXiv:0812.5112 [hep-th]].

\bibitem{Son:2009vu}
D.~T.~Son and D.~Teaney,
\emph{Thermal Noise and Stochastic Strings in AdS/CFT},
JHEP \textbf{07} (2009), 021
doi:10.1088/1126-6708/2009/07/021
[arXiv:0901.2338 [hep-th]].

\bibitem{ArmendarizPicon:1999rj}
C.~Armendariz-Picon, T.~Damour and V.~F.~Mukhanov,
\emph{k-inflation},
Phys. Lett. B \textbf{458} (1999), 209-218
doi:10.1016/S0370-2693(99)00603-6
[arXiv:hep-th/9904075 [hep-th]].

\bibitem{Garriga:1999vw}
J.~Garriga and V.~F.~Mukhanov,
\emph{Perturbations in k-inflation},
Phys. Lett. B \textbf{458} (1999), 219-225
doi:10.1016/S0370-2693(99)00602-4
[arXiv:hep-th/9904176 [hep-th]].

\bibitem{Ramos:2013nsa}
R.~O.~Ramos and L.~A.~da Silva,
\emph{Power spectrum for inflation models with quantum and thermal noises},
JCAP \textbf{03} (2013), 032
doi:10.1088/1475-7516/2013/03/032
[arXiv:1302.3544 [astro-ph.CO]].

\bibitem{Gubser:1998nz}
S.~S.~Gubser, I.~R.~Klebanov and A.~A.~Tseytlin,
\emph{Coupling constant dependence in the thermodynamics of N=4 supersymmetric Yang-Mills theory},
Nucl. Phys. B \textbf{534} (1998), 202-222
doi:10.1016/S0550-3213(98)00514-8
[arXiv:hep-th/9805156 [hep-th]].

\bibitem{Liddle:2003as}
A.~R.~Liddle and S.~M.~Leach,
\emph{How long before the end of inflation were observable perturbations produced?},
Phys. Rev. D \textbf{68} (2003), 103503
doi:10.1103/PhysRevD.68.103503
[arXiv:astro-ph/0305263 [astro-ph]].

\bibitem{Benetti:2016jhf}
M.~Benetti and R.~O.~Ramos,
\emph{Warm inflation dissipative effects: predictions and constraints from the Planck data},
Phys. Rev. D \textbf{95} (2017) no.2, 023517
doi:10.1103/PhysRevD.95.023517
[arXiv:1610.08758 [astro-ph.CO]].

\bibitem{Kovtun:2004de}
P.~Kovtun, D.~T.~Son and A.~O.~Starinets,
\emph{Viscosity in strongly interacting quantum field theories from black hole physics},
Phys. Rev. Lett. \textbf{94} (2005), 111601
doi:10.1103/PhysRevLett.94.111601
[arXiv:hep-th/0405231 [hep-th]].

\bibitem{LiteBIRD:2022cnt}
E.~Allys \textit{et al.} [LiteBIRD],
\emph{Probing Cosmic Inflation with the LiteBIRD Cosmic Microwave Background Polarization Survey},
PTEP \textbf{2023} (2023) no.4, 042F01
doi:10.1093/ptep/ptac150
[arXiv:2202.02773 [astro-ph.IM]].

\bibitem{Dvali:2000hr}
G.~R.~Dvali, G.~Gabadadze and M.~Porrati,
\emph{4-D gravity on a brane in 5-D Minkowski space},
Phys. Lett. B \textbf{485} (2000), 208-214
doi:10.1016/S0370-2693(00)00669-9
[arXiv:hep-th/0005016 [hep-th]].

\bibitem{Girardello:1999bd}
L.~Girardello, M.~Petrini, M.~Porrati and A.~Zaffaroni,
\emph{The Supergravity dual of N=1 superYang-Mills theory},
Nucl. Phys. B \textbf{569} (2000), 451-469
doi:10.1016/S0550-3213(99)00764-6
[arXiv:hep-th/9909047 [hep-th]].

\bibitem{Polchinski:2000uf}
J.~Polchinski and M.~J.~Strassler,
\emph{The String dual of a confining four-dimensional gauge theory},
[arXiv:hep-th/0003136 [hep-th]].

\bibitem{Creminelli:2001th}
P.~Creminelli, A.~Nicolis and R.~Rattazzi,
\emph{Holography and the electroweak phase transition},
JHEP \textbf{03} (2002), 051
doi:10.1088/1126-6708/2002/03/051
[arXiv:hep-th/0107141 [hep-th]].

\bibitem{Kaplan:2006yi}
J.~Kaplan, P.~C.~Schuster and N.~Toro,
\emph{Avoiding an Empty Universe in RS I Models and Large-N Gauge Theories},
[arXiv:hep-ph/0609012 [hep-ph]].

\bibitem{Baratella:2018pxi}
P.~Baratella, A.~Pomarol and F.~Rompineve,
\emph{The Supercooled Universe},
JHEP \textbf{03} (2019), 100
doi:10.1007/JHEP03(2019)100
[arXiv:1812.06996 [hep-ph]].

\bibitem{Agashe:2019lhy}
K.~Agashe, P.~Du, M.~Ekhterachian, S.~Kumar and R.~Sundrum,
\emph{Cosmological Phase Transition of Spontaneous Confinement},
JHEP \textbf{05} (2020), 086
doi:10.1007/JHEP05(2020)086
[arXiv:1910.06238 [hep-ph]].

\bibitem{Gursoy:2008bu}
U.~Gursoy, E.~Kiritsis, L.~Mazzanti and F.~Nitti,
\emph{Deconfinement and Gluon Plasma Dynamics in Improved Holographic QCD},
Phys. Rev. Lett. \textbf{101} (2008), 181601
doi:10.1103/PhysRevLett.101.181601
[arXiv:0804.0899 [hep-th]].

\bibitem{Mishra:2024ehr}
R.~K.~Mishra and L.~Randall,
\emph{Phase transition to RS: cool, not supercool},
JHEP \textbf{06} (2024), 099
doi:10.1007/JHEP06(2024)099
[arXiv:2401.09633 [hep-ph]].

\bibitem{Strassler:2006im}
M.~J.~Strassler and K.~M.~Zurek,
\emph{Echoes of a hidden valley at hadron colliders},
Phys. Lett. B \textbf{651} (2007), 374-379
doi:10.1016/j.physletb.2007.06.055
[arXiv:hep-ph/0604261 [hep-ph]].

\bibitem{Juknevich:2009ji}
J.~E.~Juknevich, D.~Melnikov and M.~J.~Strassler,
\emph{A Pure-Glue Hidden Valley I. States and Decays},
JHEP \textbf{07} (2009), 055
doi:10.1088/1126-6708/2009/07/055
[arXiv:0903.0883 [hep-ph]].

\bibitem{Fujita:2025zoa}
T.~Fujita, K.~Mukaida and T.~Tsuji,
\emph{Reheating after axion inflation},
JCAP \textbf{07} (2025), 002
doi:10.1088/1475-7516/2025/07/002
[arXiv:2503.01228 [hep-ph]].

\bibitem{Ramos:holowi}
R.~O.~Ramos,
\emph{holowi: a Fortran code to study holographic warm inflation},
Zenodo (2026), version 2.0.0,
doi:10.5281/zenodo.25772393 

\bibitem{deHaro:2000vlm}
S.~de Haro, S.~N.~Solodukhin and K.~Skenderis,
\emph{Holographic reconstruction of space-time and renormalization in the AdS / CFT correspondence},
Commun. Math. Phys. \textbf{217} (2001), 595-622
doi:10.1007/s002200100381
[arXiv:hep-th/0002230 [hep-th]].

\end{thebibliography}
\end{document}